\documentclass{aa}  
\usepackage[normalem]{ulem}
\usepackage{graphicx}
\usepackage{txfonts}
\usepackage{natbib}
\usepackage{xcolor}
\usepackage[breaklinks=true, colorlinks=true, linkcolor=blue, citecolor=blue, urlcolor=blue]{hyperref}
\usepackage{booktabs}
\usepackage{linenoaa}
\usepackage{mathtools}
\usepackage{multirow}

\providecommand{\gmag}{\ensuremath{G}}
\providecommand{\gbp}{\ensuremath{G_{\rm BP}}}
\providecommand{\grp}{\ensuremath{G_{\rm RP}}}
\providecommand{\gbpz}{\ensuremath{G_{\rm bpz}}}
\providecommand{\grpz}{\ensuremath{G_{\rm rpz}}}

\newcommand\gaia{\textit{Gaia}\xspace}
\newcommand\gdr[1]{\gaia\ DR#1}

\newcommand\figref[1]{Fig.~\ref{#1}}

\newcommand\tabref[1]{Table~\ref{#1}}

\makeatletter
\renewcommand*\aa@pageof{, page \thepage{} of \pageref*{LastPage}}
\makeatother

\newcommand{\orcit}[1]{\protect\href{https://orcid.org/#1}{\protect\includegraphics[width=8pt]{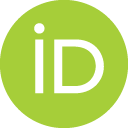}}}

\makeatletter
\renewcommand*\maketitle{%
  \thispagestyle{firstpage}
\begingroup
    \if@wideboxfn
    \setlength\bibindent{1.4\parindent}
    \else
    \setlength\bibindent{\parindent}
    \fi
    \renewcommand*\thefootnote{\@fnsymbol\c@footnote}%
    \renewcommand\@makefntext[1]{%
    \ifaa@longfn\hsize\textwidth\fi
    \noindent
    \hb@xt@\bibindent{\hss\@makefnmark\enspace}##1}
  \ifaa@twocolumn
  \begingroup
    \begin{aa@strip}
          \aa@maketitle
    \end{aa@strip}
    \@thanks            
  \endgroup
  \else
    \begingroup
      \let\thanks\footnote
      \aa@maketitle
    \endgroup
  \fi
\endgroup
  \setcounter{footnote}{0}%
}
\makeatother
\begin{document}

\title{Gaia Data Release 4:}
\subtitle{Physical properties of small Solar System bodies from G, BP, and RP photometry}

\author{
A. Cellino\inst{1}\thanks{Corresponding author: A. Cellino, e-mail: alberto.cellino@inaf.it},
L. Galluccio\inst{2,3},
K. Muinonen\inst{4,5},
P. Tanga\inst{2},
A. Dell'Oro\inst{6},
F. De Angeli\inst{7},
T. Pauwels\inst{8},
A. Penttila\inst{4},
W. Roux\inst{9},
A. Barbier\inst{9},
C. Fouron\inst{10},
A. Polidoro\inst{11}
}
\institute{
        INAF, Torino Astrophysical Observatory, 20, strada Osservatorio, 10025 Pino Torinese, Italy
\and Université Côte d’Azur, Observatoire de la Côte d’Azur, CNRS, Laboratoire Lagrange, Bd de l’Observatoire, CS 34229, 06304 Nice Cedex 4, France
\and INAF - Osservatorio Astronomico di Roma, via Frascati 33, I-00078 Monteporzio Catone (Roma), Italy
\and Department of Physics, University of Helsinki, P.O. Box 64, FI-00014, Helsinki, Finland
\and Finnish Geospatial Research Institute FGI, Vuorimiehentie 5, FI-02150 Espoo, Finland
\and Istituto Nazionale di Astrofisica (INAF)
Osservatorio Astrofisico di Arcetri
Largo Enrico Fermi, 5
I-50125 Firenze (FI), Italy
\and Institute of Astronomy, University of Cambridge, Madingley Road, Cambridge CB3 0HA, UK
\and Royal Observatory of Belgium, Ringlaan 3, 1180 Brussels, Belgium
\and CNES Centre Spatial de Toulouse, 18 avenue Edouard Belin, 31401 Toulouse Cedex 9, France
\and Telespazio for CNES Centre Spatial de Toulouse, 18 avenue Edouard Belin, 31401 Toulouse Cedex 9, France
\and Thales Services Numeriques  for CNES Centre Spatial de Toulouse, 18 avenue Edouard Belin, 31401 Toulouse Cedex 9, France
}

\abstract{
      {Context: The photometric data for small Solar System Objects (SSOs), in particular for asteroids, which are included in \gdr{4} constitute an unprecedented source of information about these bodies.}\\ 
      {Aims: In this paper, we give an overview of SSO photometric data processing and validation techniques adopted for \gdr{4}.}\\
      {Methods: We adopted a "genetic" algorithm to compute an inversion of asteroid photometric data in order to determine the physical parameters which determine the
      observed magnitudes, with some simplifications to minimize the time needed to process tens of thousands of objects. The validation is based also on an analysis of the behaviour of measured magnitudes as a function of the phase angle at the epochs of observations, and on the comparison of photometric inversion results with the evidence coming from decades of ground-based photometry of a statistically significant sample of objects. In addition, an analysis has been performed to test the agreement of \gaia photometric data against the evidence coming from analysis of \textit{in situ} data obtained by space probe rendezvous with a couple of well-studied asteroids. The compatibility of photometric inversion results with the evidence shown by asteroid families has also been checked. } \\
      {Results: The results indicate that both the obtained phase - magnitude relations and the results of photometric inversion, with particular attention to the determination of the rotation period, are reliable in a very large interval of apparent magnitudes. The total number of photometric inversions obtained for numbered asteroids after applying a few acceptability criteria is 55\,510, including thousands of objects for which we have not yet any reliable information based on ground-based photometric data.}   \\
      {Conclusions: \gdr{4} photometric data mark a cornerstone in asteroid photometry, and will be the base for further studies aimed at understanding the current properties (including the geometric albedo) and general evolution of the asteroid population.}
} 

\keywords{minor planets, asteroids: general – techniques: photometric}

\titlerunning{Processing and validation of Gaia photometry of Solar System Objects}
\authorrunning{A. Cellino et al.}
\maketitle
\nolinenumbers

\section{Introduction}\label{sec:intro}

In this paper, we present the results of the processing of \gaia photometric data obtained for Solar System Objects (SSOs), which are included in the fourth \gaia data release (\gdr{4}). A most general description of the \gdr{4} results is given in \citet{DR4-DPACP-297}.
Compared to \gdr{3}, the number of observations of SSOs has now significantly
increased in \gdr{4}, which includes observations of small SSOs gathered during a longer time span, including the whole nominal mission phase, spanning from 5 August 2014 to 20 January 2020, but not yet the results obtained during the subsequent extensions of the mission.

Although \gaia carried out observations of different classes of SSOs,
including natural satellites of planets, comets, and some transneptunian objects \citep{2026gdr4.reptE..12M},
the photometric analyses described in this paper concern uniquely data obtained
for the population of numbered asteroids (i.e., asteroids having orbits determined with
highest accuracy). These objects are located in different regions of the Solar System, from the so-called near-Earth-object region, up to the so-called Jupiter Trojans orbiting the Sun at a distance of 5.2 au. The reason why the asteroids are
so important sources for photometric studies based on \gaia data is that they are
ideal targets in many respects. The knowledge of their orbits is sufficient to make it possible to predict accurately the epochs of their transits in the field of view of \gaia. During \gaia's operational lifetime, most asteroids
can be observed many times, depending on their varying
apparent magnitudes and orbital properties. The variation of the apparent magnitude of an object at different epochs can be exploited to assess some of its unknown physical properties.

Here and in the rest of this article, we call "transits" the events corresponding to the passage of any given object in the field of view of \gaia. It is important to note that during an SSO transit, the image of the object exhibits a progressive shift of its photocenter in the different astrometric and photometric CCDs, due to the fact that the apparent motion of an SSO is different from that of a star. This apparent motion can 
even in some cases cause an object to exit from its assigned observing window before the end of its transit.

Following this very general introduction, the paper is organized as follows. Section 
\ref{sec:obs} describes the data reduction pipeline of \gaia photometric data for SSOs, including the most immediate criteria for data acceptance or rejection. 
Section \ref{sec:proc} explains how G-band data are processed and the most important 
properties that have been taken under consideration for the purposes of validation
based on the observed phase-magnitude relation. Section \ref{DataInversionValidation} describes
the data validation based on the computation of the so-called 
photometric inversion, with some indirect check coming also from the computed rotation 
of members of asteroid dynamical families.
Section \ref{sec:insitudata} presents the results of  
validation of \gdr{4} photometric data collected for a few asteroids 
that in the past were visited \textit{in situ} by space probes. Section \ref{sect:BPRP} describes 
some analysis of \gaia BP and RP (low-resolution blue and red photometer, respectively)
magnitudes obtained for a small sample of objects, confirming that the treatment of 
asteroid photometric data is much more stable if the analysis is limited to G-band data 
only, although some colour index data are expected to be exploited in the future for important 
applications, including the determination of asteroid albedoes. Some general conclusions
and possible future developments are summarized in Section \ref{sect:conclusion}.

\section{SSO photometric data}\label{sec:obs}

In \gdr{4}, there are 7\,123\,579 transits of numbered asteroids from (1) Ceres up to (826802), having a recorded G-band photometry measurement. The nominal errors on the G magnitudes included in this analysis vary: 5\,447\,667 of them (76\%) have G magnitude uncertainties up to 0.05 mag, 46\,019 (1\%) have G-band 
uncertainties > 0.1 mag.
The amount of transits of unnumbered asteroids is much lower, 46\,108, of whom 21\,623 have an associate G magnitude. A detailed analysis of these objects is postponed to \gdr{5}.

As a first step, the G mag photometry of SSOs was processed using CCD-level epoch photometry routines "PhotPipe", \citep{DR4-DPACP-281} developed by the \gaia team devoted to most general photometric processing techniques. 
 
The photometric processing of SSOs, however, is made more complicated than that for stellar targets, due to the apparent motion of SSOs on the field of view of \gaia. For each object, the purely photometric information produced by preliminary processing was then complemented by analyses of the reliability of the astrometric data obtained at each recorded transit.

Among the recorded fluxes obtained in G-band by the AF1-AF9 astrometric CCDs, only those leading to an acceptable SSO astrometric position were used to compute the photometry. In other words, the adopted criteria to accept any individual recorded flux value for SSO photometric analysis required also the availability of an accurate astrometric position for each accepted CCD flux.

Some rejection filters were applied to individual CCDs based on information coming from preliminary photometric processing and by the \gaia IDT (Initial Data Treatment) system. In particular, transit photometry was discarded whenever the transit faced at least one of the following issues: 
\begin{itemize}
\item no flux calibration or calibration failure;
\item photometric transit removed due to pre-filtering based on values of some preliminary  control flags; 
\item transit affected by some anomalous satellite event.
\end{itemize}

Then, the average G-band flux was computed using the weighted averages of the accepted validated fluxes recorded by individual CCDs. 

Let $w_{f_i}$ be the weight of the flux (AF$_i$), defined as 
\begin{equation}
w_{f_i} = \frac{1}{(errfl_i)^2}, 
\end{equation}
where $errfl_i$ is the flux error, and the indices $i = 0,\ldots,8$ correspond to AF1--AF9. The G-band flux $\Phi$ is then
\begin{equation}
    \Phi = \left(\sum_{i} w_{f_i}\, flux_i\right) \left(\sum_{i} w_{f_i}\right)^{-1}.
    \label{E:cu4_sso_g_flux}
\end{equation}

The average magnitude value \gmag\ was calculated by using the average G-band 
flux $\Phi$ and the magnitude zero point value $\gmag_0$ computed by 
PhotPipe:
\begin{equation}
\gmag = -2.5 \log\Phi + \gmag_0. \label{E:cu4_sso_g_mag},
\end{equation}

In \gdr{4}, in addition to the accepted G-band data, the epoch-integrated BP and RP fluxes with their uncertainties and the corresponding \gbp\ and 
\grp\ magnitudes for asteroid targets are also published. 

Epoch fluxes and magnitudes were filtered out whenever the epoch faced one of these issues: 
\begin{itemize}
    \item affected by numerical saturation;
    \item affected by hot column.
\end{itemize}

The measurements of the \gbp\ and \grp\ magnitudes were obtained based on
the fluxes recorded by the BP and RP detectors, but only for objects whose G-band
fluxes were not filtered out for any reason. 
\gbp\  was calculated using {\texttt{bp\_flux}} and the $\gbpz$ zero point computed by PhotPipe: 
\begin{equation}
\gbp = -2.5 \log{bp\_flux} + \gbpz. 
\end{equation}
\grp\ was calculated using \texttt{rp\_flux} and the $\grpz$ zero point computed by PhotPipe: 
\begin{equation}
\grp = -2.5 \log{rp\_flux} + \grpz. 
\end{equation}
For \gdr{4}, $G_0$ = 25.6273, $\gbpz$ = 25.3373 mag and $\grpz$ = 24.7747 mag.

Several filtering steps were applied on the basis of the computed value of the magnitudes and their uncertainties. All epoch magnitudes with values above 20.7~mag or formal uncertainties above 0.2~mag were filtered out and are not 
included in the archive. All epoch fluxes and magnitudes with relative uncertainties above $0.3$ were also filtered. 
To remove bad photometric data, we decided not to publish epoch data, whenever one of the following conditions occurred: 
\begin{itemize}
    \item ($\gmag < 14.5$  \textnormal{\&} $\gmag-\grp>1$) OR ($\gmag \geq14.5$ \textnormal{\& } $\gmag-\grp>\gmag-13.5$),
    \item $(\gmag<14.5$ \textnormal{\& }$\gmag-\gbp>0.1)$ OR $(\gmag\geq14.5$ \textnormal{\&} $\gmag-\gbp>\gmag-14.5)$,
    \item($rp\_flux\_error>100$ \& $rp\_flux\_error/rp\_flux > 0.01)$ OR $(bp\_flux\_error > 150$ \& $bp\_flux\_error/bp\_flux > 0.01)$.
\end{itemize}
Moreover, epoch measurements between revolution days 1122.5 and 1142.5 were also removed, due to some known problems affecting \gaia data obtained in those epochs as a consequence of problems of stability of the satellite following an impact with a small meteoroid. Values filtered out or not computed (due to the absence of data provided by PhotPipe) were removed from the output. 

The uncertainty for SSO G-band photometric flux, referred to as $\Phi_{\rm err}$, was computed using uncertainty propagation for the weighted average photometry measured on the corresponding AF1-AF9 astrometric CCDs actually used:
\begin{eqnarray}
    \Phi_{\rm err} &=& \left(\sqrt{\sum_i w_{f_i}}\right)^{-1}.
\end{eqnarray}

The uncertainties for the SSO \gmag, \gbp, and \grp\ photometric fluxes were finally renormalized by adding quadratically 
additional flux errors depending on the apparent magnitude range of
the SSO (see the documentation for further details\footnote{(\url{ https://gea.esac.esa.int/archive/documentation/GDR4/Data_analysis/chap_cu4sso/sec_cu4sso_processingsteps/ssec_cu4sso_photometryerrormodel.html}}).

As mentioned above, the BP and RP fluxes, errors, and magnitudes were removed in 
all cases for which the
reduction of the G-band data was found to produce unacceptable output.
The values of the G, BP, RP photometry are available in the table \texttt{gaiadr4.sso\_observation}.
    
\section{Processing}\label{sec:proc}

The validation of \gaia photometric data is based on a
preliminary conversion of apparent brightness data (expressed in magnitudes) into
so-called reduced magnitudes, namely magnitudes for which the known dependence 
upon distance from both the Sun and the observer (\gaia itself) is taken into 
account. Reduced magnitudes correspond to observing circumstances in which an 
object is observed at a fixed $1$ au distance from both the Sun and the observer.
The formula to convert apparent magnitudes $m_{\rm app}$ into reduced magnitudes 
$m_{\rm red}$ follows from the simple dependence of the apparent magnitude 
on the inverse square of the distance, and is the following:
\begin{equation}
m_{\rm red} = m_{\rm app} - 5.0 \log_{10}(D_{\rm Sun}\ \cdot D_{Gaia}),
\end{equation}
where $D_{\rm Sun}$ and $D_{Gaia}$ are the distance in au of the target object 
from the Sun and from \gaia, respectively. The reduced magnitude is also directly 
available in the table \texttt{gaiadr4.sso\_observation.g\_mag\_reduced}.

Once this conversion is done, it is possible to use reduced magnitudes to 
check their consistency with two main expected properties: the first is 
the relation between reduced magnitudes and the phase angle at the epoch of each 
photometric measurement, the phase angle being the angle between the directions 
to the Sun and to the observer as seen from the target object. The phase angle is
therefore a parameter depending on the illumination conditions
of the target at each epoch of observation. The second property is more 
complicated. It is based on the fact that at each epoch of photometric 
measurement, the reduced magnitude is dependent upon a number of 
properties of the target object, including the rotation state determined by its 
rotation period, its shape, the orientation of its spin axis, and the light 
scattering properties of its surface.
Based on this, it is possible to compare at each epoch of photometric measurement
the measured reduced magnitude of the object and that which must be expected 
based on its physical and spin properties. These properties are generally unknown
\textit{a priori}, but in principle they can be simulated. Based on this idea, it 
is generally possible to carry out a so-called inversion of photometry, aimed at
determining simultaneously the spin, shape and surface properties of the target 
object which are found to produce reduced magnitudes in agreement with the observations. 

\subsection{Analysis of the phase - magnitude behaviour} \label{ssec:phaseang}

It is known that small Solar System objects tend to become increasingly fainter (their reduced magnitude increases) when they are observed at increasingly higher phase angles. This fact can be exploited to check the general photometric behaviour of asteroids observed in DR4. Of course, one has to take into account that, over spans of time of weeks and months, any given object will exhibit relevant changes in brightness (reduced magnitude), which are due, in addition to its rotational state,  to differences in the time-dependent fraction of the illuminated surface facing the observer at different epochs.
\begin{figure}[ht]
     \centering
         \includegraphics[width=0.490\textwidth]{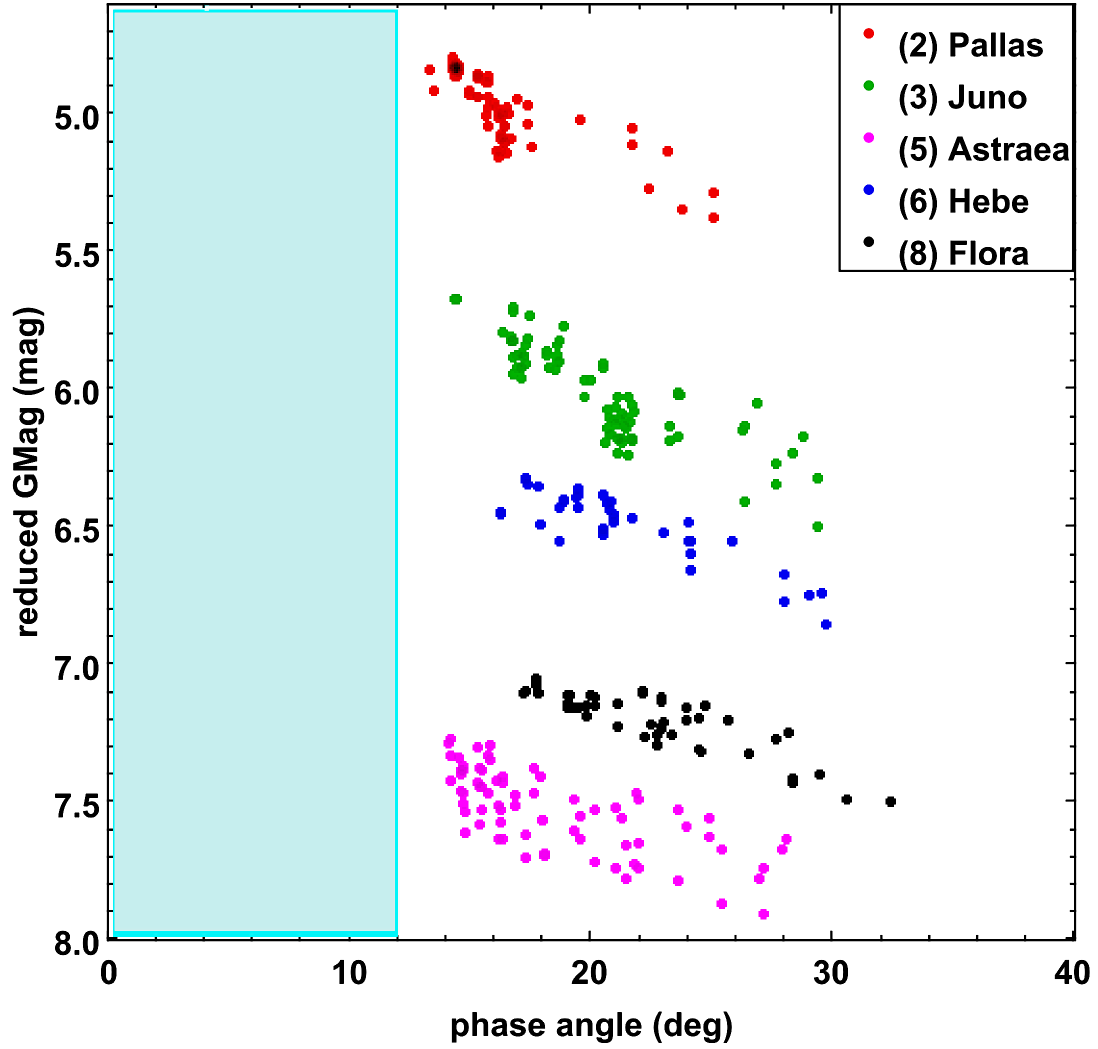} 
         \caption[Phase-magnitude data for a few bright asteroids]{Phase-magnitude data for the asteroids (2), (3), (5), (6), (8). As for the choice to mark a large region of this plot completely
         devoid of data, see text.}
         \label{fig:23568}
\end{figure}

Figure \ref{fig:23568} shows, as an example, the phase - reduced magnitude data
for the bright asteroids (2) Pallas, (3) Juno, (5) Astraea, (6) Hebe, and 
(8) Flora. 
As expected, based on current knowledge of the phase-magnitude behaviour of asteroids, the overall trend is on the average linear for each object in the interval of phase angles covered by the \gaia observations. On the other hand, the noise due to overall changes in brightness at similar phase angle but at different epochs is also evident for each object. This is due to the fact that an asteroid observed in similar illumination conditions, but at different epochs corresponding to different observing circumstances can exhibit remarkable differences in brightness, mainly depending, in general terms, on its overall shape, surface properties, and pole orientation. 

Another important message, conveyed by Fig. \ref{fig:23568}, is the lack of 
photometric data taken at phase angles between $0^\circ$ and about $12^\circ$.
This is a consequence of the sky scanning properties of \gaia 
\citep{DR3-DPACP-150}, which do not allow to observe asteroids when they are
close to solar opposition. Of course, one has to take into account that the objects
shown in Fig. \ref{fig:23568} are typical main-belt asteroids. The $12^\circ$ minimum
phase limit is broken by objects orbiting the Sun at larger heliocentric distances,
but the practical impossibility to observe SSOs very close to solar opposition is
in any case real.

This fact has important consequences. In particular, 
\gaia photometric data for asteroids cannot be used to derive directly an evaluation
of the absolute magnitude $H$, defined as the reduced magnitude measured at zero 
phase angle. The reason is that asteroid reduced magnitudes are known to exhibit 
a non-linear surge of brightness at phase angles shorter than about $5^\circ$. 
This surge is generally unpredictable, being due to surface properties 
(composition, roughness, texture) that are generally not known. 
This means that any extrapolation of the reduced magnitude to zero phase angle 
in order to evaluate $H$ is subject to large uncertainty. 

\subsubsection{Data validation and criteria for analysis of Phase-magnitude behaviour}\label{ssec:phasemagValidation}

\begin{figure}[t]
     \centering
         \includegraphics[width=0.49\textwidth]{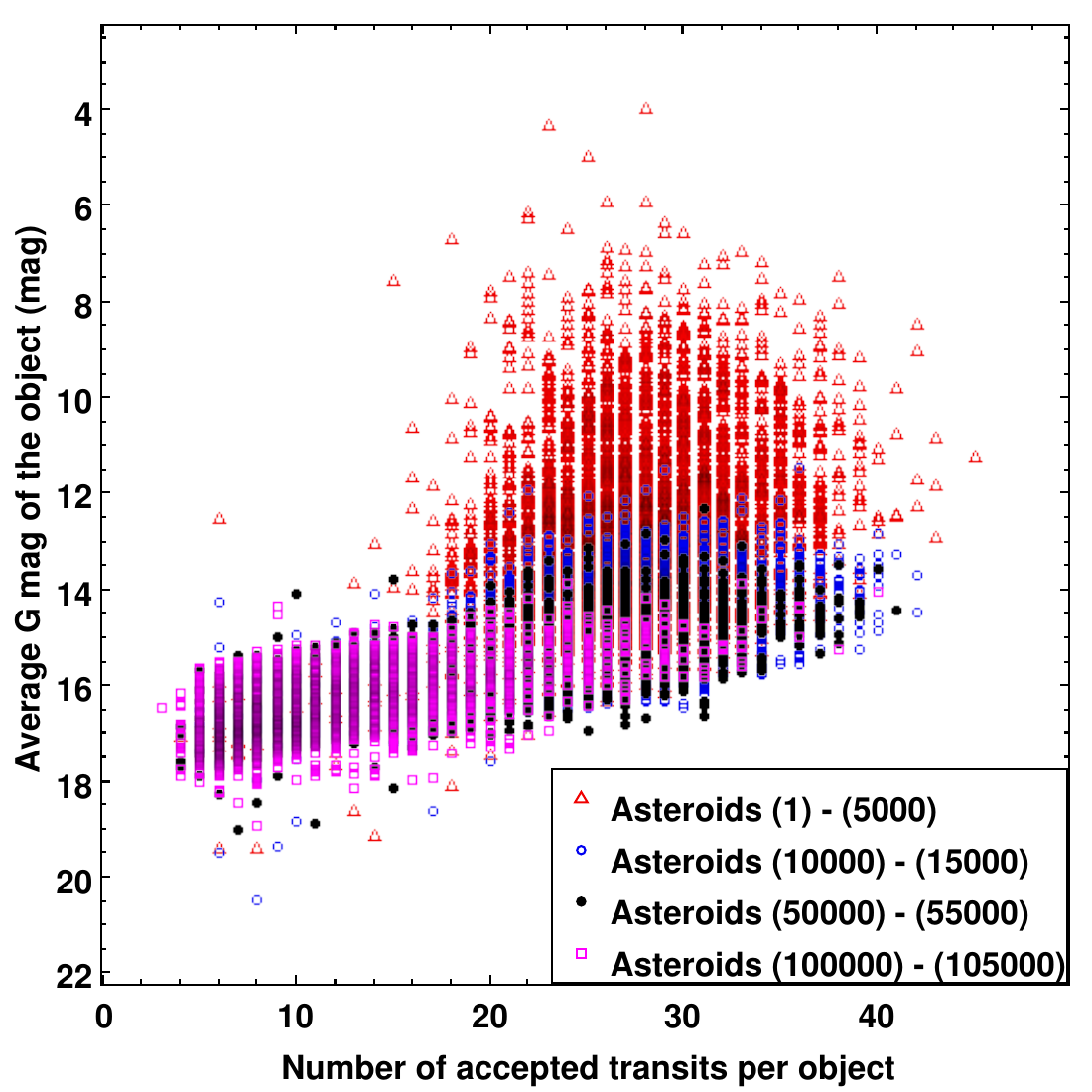} 
         \caption[Number of transits - average \gmag\ for a sample of $12709$ asteroids]{Number of transits per object - average \gmag\ plot for a sample of  $12709$ asteroids in different intervals of brightness (see text).}
         \label{fig:NtransAvemag}
\end{figure}

According to current knowledge, the slope of the linear phase-magnitude
relation for the asteroids tends to be found in an interval between 
approximately $0.02$ mag/deg and $0.055$ or $0.06$ mag/deg, mostly
related to the geometric albedo of the surface. This fact can be exploited 
to check whether \gaia phase-magnitude data are compatible with the expectations. In so doing, 
we applied some smoothing of the data, including diurnal averaging of 
measurements in order to minimize lightcurve effects, and we rejected objects 
observed over exceedingly short intervals of phase angle (less than $5$ degrees). 
Figure \ref{fig:NtransAvemag} shows a plot of average reduced G-band   magnitude 
vs. the number of \gaia observations for numbered asteroids having their 
identification numbers between $(1)$ and $(5000)$, between $(10000)$ and 
$(15000)$, between $(50000)$ and $(55000)$, and between $(100000)$ and 
$(105000)$. This set of $12\ 709$ asteroids is representative of the behaviour of 
objects in different ranges of reduced magnitudes, from very bright to faint. 
The computed best-fit of the available phase - reduced magnitude data is largely 
dependent for each object on the number of recorded transits, which in turn depends 
on the magnitude of the body. In Fig. \ref{fig:NtransAvemag}, the brightness is 
expressed as the average of the reduced G magnitude at the epochs of the different recorded 
transits of each object. 
Fig. \ref{fig:NtransAvemag} shows that asteroids having lower identification 
numbers are significantly brighter, and for them the number of measurements 
per object rarely turns out to be less than $20$.
The number of transits per object tends to decrease as the asteroid identification 
number increases. The reason is that objects increasingly close to the 
limit of detection of \gaia can be too faint to be measured with acceptable magnitude
uncertainties.

The presence of a few objects having small numbers of accepted transits, 
including also some that are expected to be bright (having identification
number $< 5000$), is apparently puzzling. This apparent inconsistency,
however, is explained by looking at 
the details of the data. These cases happen for asteroids with peculiar 
orbital properties, including Mars-crossers and different classes of 
near-Earth asteroids, which are usually too faint to be detected by 
\gaia, but are observable in particularly favourable circumstances.

\begin{figure}[ht]
     \centering
         \includegraphics[width=0.49\textwidth]{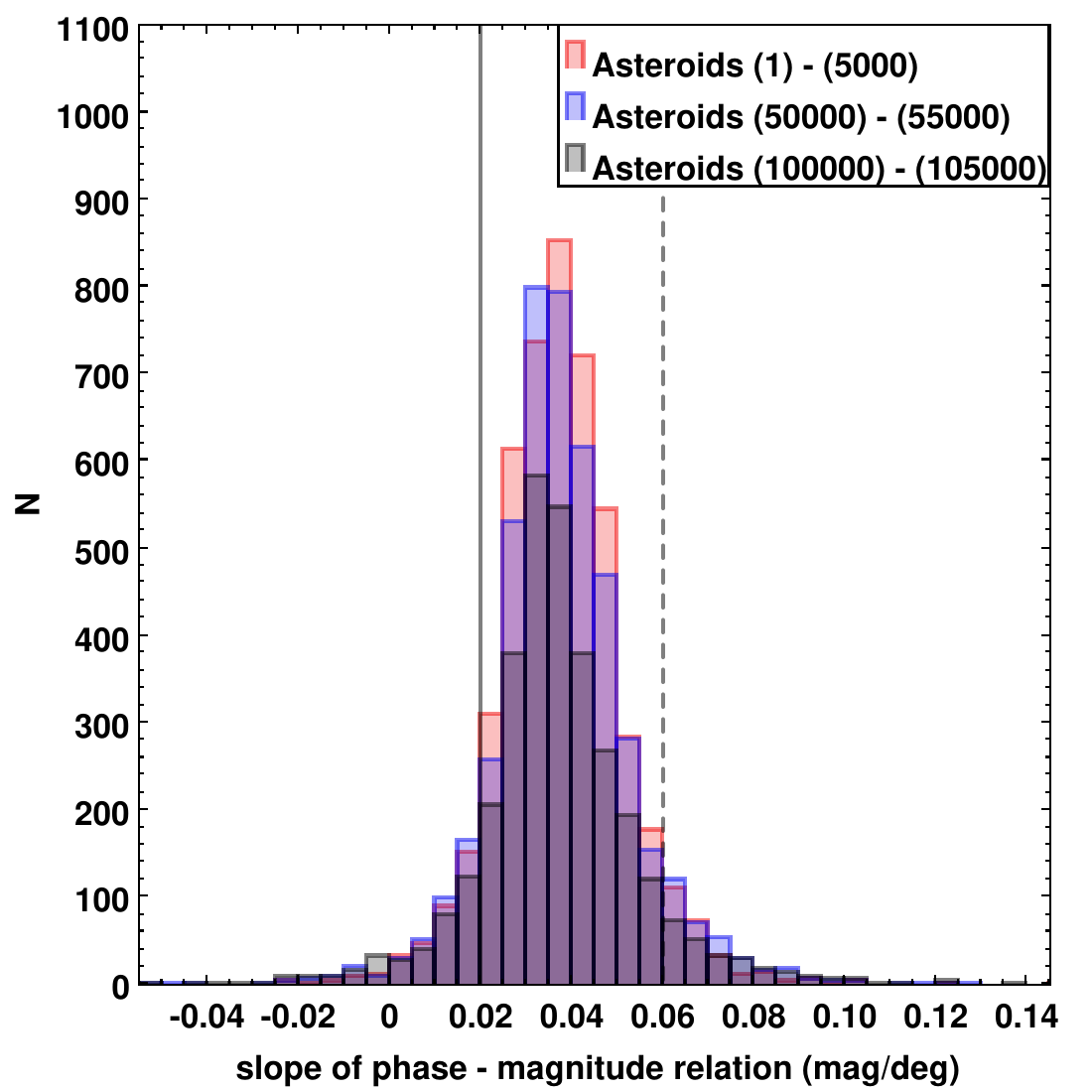} 
         \caption[Histogram of phase-reduced magnitude data]{Histogram of phase-reduced magnitude data for asteroids numbered between $(1)$ and $(5000)$, between $(50000)$ and $(55000)$ and between $(100000)$ and $(105000)$ (see text).}
         \label{fig:histmagphaseslopes}
\end{figure}
\begin{figure}[ht]
     \centering
         \includegraphics[width=0.49\textwidth]{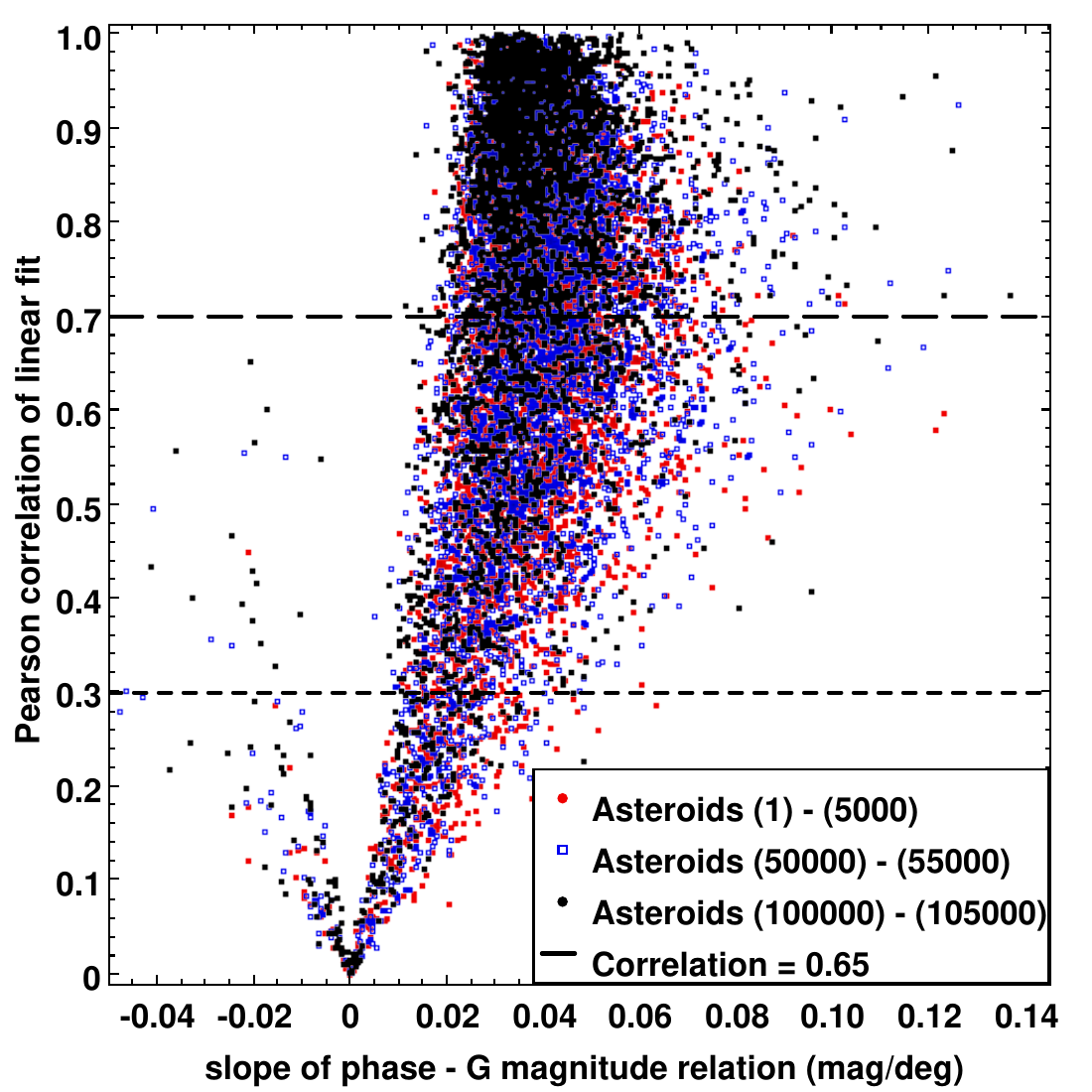}
         \caption[Correlation vs. photometric slope plot for the same set of objects shown in Fig. \ref{fig:histmagphaseslopes}]{Correlation vs. photometric slope plot for the same set of objects shown in Fig. \ref{fig:histmagphaseslopes}}
         \label{fig:corrslopes}
\end{figure}
Figure \ref{fig:histmagphaseslopes} shows
a histogram of the computed best-fit phase-magnitude relations for the objects shown in Fig. 
\ref{fig:NtransAvemag}, but after dropping for sake of clarity the data referring to 
asteroids having identification number between $(10000)$ and $(15000)$. This histogram 
shows that a large majority of the objects exhibit phase-magnitude slopes between $0.02$ 
and $0.06$ mag/deg, in agreement with expectations. 
Cases of very low, or even negative, phase-mag slope values exist, but they are mostly 
associated with objects having a poor correlation of their linear best-fit data. This can 
be seen in  
Fig. \ref{fig:corrslopes}, which shows for the same sample of objects a plot of the 
resulting Pearson correlation of the phase-magnitude relation as a function of 
the corresponding linear best-fit slope. 

It is remarkable that the faint objects in our sample, that is, those having identification numbers
larger than $(50000)$ or ($100000$), tend to exhibit high linear correlations and narrower 
distributions of the phase-magnitude slope as compared to brighter objects. This 
can be due to a variety of reasons, including also differences in abundances of 
objects of different albedo in different regions of the asteroid main belt.
On one hand, the general decrease of
apparent brightness for objects orbiting at larger heliocentric distances implies that 
only those that are intrinsically brighter (having higher albedo) are measurable by
\gaia over a large range of heliocentric distances. Taking into account that higher 
albedos tend to produce shallower phase-magnitude relation, \citep{Shevetal2016, 
Penttilaetal2016}, this may explain 
why objects having identification numbers up to $5000$ tend to exhibit a wider
range of phase-magnitude slope values, larger than those of more distant objects in the outer main belt, which tend to exhibit shallower slopes.

The figures above confirm that objects, characterized by phase-magnitude slopes in the 
interval between $0.02$ and $0.055$ or $0.06$ mag/deg, represent the vast majority of the 
objects exhibiting a decent or even excellent linear correlation of the phase-magnitude data
in a range of photometric slopes that are in good agreement with ground-based evidence. 
The existence of a non-negligible number of objects characterized by most 
extreme, or even aberrant
values (like negative values) of their phase-magnitude slope generally 
correspond to poor linear correlation of the phase-magnitude data, and may be possibly 
related to exceedingly low numbers of recorded transits, corresponding to narrow intervals
of phase angle, or 
to large magnitude uncertainties, or to rare surface properties. In a very small number
of cases, also the possible presence of incorrectly recorded magnitudes (see also section 
\ref{ssec:Somemagnitudeproblems}) can be considered.

\subsection{Inversion of SSO photometry} \label{ssec:photinv}

The determination of shapes and rotation states, including the rotation period
and the orientation of the spin axis, is a traditional purpose of asteroid 
photometry. A continuous, time-dependent change of SSO brightness is due to the 
interplay of the rotation around the spin axis, and to the fact that the object's shape 
is in general non-spherical. This produces in short timescales a cyclic variation of 
luminosity due to rotation. In particular, the amplitude of such shape-dependent
variation increases for more elongated objects. Over long timescales, a slower, 
but equally important, variation is due to a progressive change of the 
Sun-observer-target configuration. 
The resulting time-dependent variation of brightness depends upon some basic  
physical parameters of the object, including, in addition to its shape, its pole 
orientation and its surface light-scattering properties. Since the time-dependent 
brightness of bodies like the asteroids depend on a large variety of physical 
properties that are \textit{a priori} unknown, large numbers of
sparse photometric data collected by \gaia over years of observations can be used 
to determine these parameters.

Photometric inversion is the general term used to indicate a variety of techniques
developed to infer physical properties of SSOs from disk-integrated photometric 
data. The basic idea is to exploit 
available measurements of the reduced magnitude, 
obtained at different epochs in a large variety of
observing circumstances, to infer the values of the physical 
properties which determine the photometric behaviour.

Having a set of sparse reduced magnitudes of the same object taken at 
different epochs, it is convenient to work in terms of differences with respect to
one of them taken as a reference (usually, the first measurement). In this way, 
any dependence upon light-scattering properties of the surface can be strongly 
reduced, under the assumption that the surface of the object is homogeneous. This 
reduces the time dependence of the measured brightness data to a function of the 
rotation period, the overall shape, the orientation of the spin axis, and the 
dependence upon the illumination conditions, described in terms of the phase 
angle.

In our treatment of light-scattering effects, it is assumed that SSO surfaces are 
homogeneous and scatter incident sunlight according to a Lommel-Seeliger relation.
The corresponding dependence of brightness on phase angle, in addition to the case
of a spherical body, has been resolved analytically for a triaxial ellipsoid shape
by \citet{Muinonen2015}. In particular, a simple, linear dependence upon the 
phase angle summarizes the overall effect of the mechanisms of single and multiple
scattering of sunlight incident onto the surface, in agreement with the evidence 
coming from G magnitude data discussed in Section \ref{ssec:phaseang}).

In the case of \gaia data, the need to treat large numbers of 
objects, each one observed at tens of different epochs, obliges us to 
adopt an approach based on a very simple shape model, namely a triaxial
ellipsoid shape with axes $a \ge b \ge c$.  Working in terms of
magnitude differences among different transits, this shape model is 
described by two parameters only, namely the two $b/a$ and $c/a$ axial 
ratios. This choice allows us to use analytical relations to compute 
the expected brightness (determined by the illuminated fraction of the 
surface seen by the observer, assuming a Lommel-Seeliger scattering 
law) in any given observing circumstance, dramatically decreasing the 
amount of necessary computing time. 
The \textit{a priori} choice of a simple triaxial ellipsoid shape model is a 
constraint that obviously affects the results of photometric inversion. On the
other hand, triaxial ellipsoids are expected to be reliable approximations of a
real shape in many cases, because they allow reasonable fits of a large variety 
of possible cases, ranging from spheres and spheroids to very elongated shapes 
(disks and cigar-like).

Our photometric inversion of \gdr{4} data is based on a so-called genetic 
algorithm approach. This kind of algorithm performs a search for a set of 
unknown physical parameters of any given object, looking for a 
minimization of the difference between the set of measured magnitudes and those
computed by the algorithm for the same epochs. 

This same algorithm had been applied in the past to perform photometric inversion
of simulated data \citep{Santanaetal2015}, of data from the HIPPARCOS satellite 
\citep{Cellinoetal2009}, as well as of the scarce \gaia data obtained at the 
epoch of \gdr{2} \citep{Cellinoetal2019DR2} and the larger but still limited 
data from \gdr{3} \citep{Cellinoetal2024}.

Because the algorithm has been extensively described in previous papers and also in the relevant chapter in the \gdr{4} documentation 
\citep{2026gdr4.reptE..12M}, we will provide here only a concise 
description of it.

The idea is to determine the best possible values for the set of seven 
parameters which determine the magnitude of a triaxial ellipsoid body 
measured in all possible observing circumstances.
These parameters are: the spin period $P$, the pole
ecliptic longitude, the pole ecliptic latitude, the axial ratio $b/a$,
the axial ratio $c/a$, the slope of an assumed linear dependence of the
reduced magnitude upon the phase angle, and a value for the initial 
rotation angle of the object at the epoch of the reference observation 
epoch, chosen to be the first observation in chronological order.
Each possible inversion solution consists of a determination for each 
of these seven parameters.

Due to the intrinsic properties of a genetic approach, one single run of the 
algorithm does not necessarily find the best possible solution 
because any single genetic evolution of the parameters can be trapped in some 
secondary minima of the residuals that are hard to improve. It is therefore 
necessary to run the algorithm several times for each object,  
in order to obtain in different runs at least one solution that produces the 
best minimization of the residuals.  

Here, some compromise must be found between the necessary execution time and 
the number of different genetic attempts needed to find the best possible 
solution. In the computations carried out for \gdr{4}, after some tests, this 
optimal number of genetic attempts has been chosen to be $30$ per object. 
This value is larger than the number of $15$ genetic attempts that were made for \gdr{3}.

In the following sections, we will show that raising the number of genetic attempts as described above led to a remarkable improvement of the results of photometric inversions obtained for \gdr{4} data.

\section{Data validation for photometric inversion}
\label{DataInversionValidation}

\subsection{Generalities}
\label{Generalities} 

The photometric inversion algorithm produces a final set of shape, spin and surface scattering properties.
We note that there are cases in which two different solutions for the 
orientation of the spin axis and/or the values of the axial ratios and/or the 
phase-magnitude slope may be found. As mentioned in Sections \ref{CriteriaAssumptions} and \ref{DAMIT}, an ambiguity about the 
determination of the spin axis orientation is quite common in the literature. 
However, multiple solutions can be accepted only when they correspond to an 
identical value for the computed spin period. Here, "identical"
means two different period solutions differing by less than $0.0015$ hours.
We are aware that such a fixed tolerance limit is rigid, and should be in principle depending on the rotation period and on the temporal baseline of the observations. However, taking into account that we do not consider very rapid rotators (see Section \ref{CriteriaAssumptions}) and that in the vast majority of cases the above-mentioned limit corresponds to just a few seconds, which is suitable for our purposes, we do not want to add further complications that are generally not really necessary. We note, however, that the adopted limit may be quite  severe for very slow rotators. 
Note also that a sign is assigned to the rotation period parameter, following
IAU conventions. Accordingly, the ecliptic latitude of the pole is always given 
as a positive value. In all cases in which the ecliptic latitude of the pole would turn 
out to be negative, meaning that the sense of rotation is opposite, the ecliptic latitude is 
set to its positive value, the ecliptic longitude of the pole is increased by 
$180^\circ$, and the sign of the period is set to its negative value. This means that the 
obtained inversion solutions give also the sense of rotation of the objects.

Because the results of photometric inversion are deeply influenced by the 
photometric quality of the available data,  
photometric inversion has been attempted only for SSO targets having 
at least $25$ recorded transits, each one being characterized by a  
corresponding apparent magnitude having a nominal uncertainty better than
$0.05$~mag at the epoch of transit. 

Among the total number of 432\,001 numbered asteroids, for which we have 
photometric measurements, those having less than $25$ acceptable transits 
(i.e., considering the maximum acceptable \gmag\  
uncertainty per transit) are 354\,569. We are left, therefore, with a total of 
77\,432 asteroids. For these objects, we carried out photometric inversion.

\subsection{Criteria and assumptions}
\label{CriteriaAssumptions}

Among the 77\,432 photometric inversion solutions mentioned above, we applied 
some \textit{a priori} criteria to filter out preemptively those of them 
suspected to be scarcely reliable. In particular, we discarded immediately 
("criterion 1")
all photometric inversion solutions giving values $<0.02$ or $>0.060$ mag/deg 
for the slope of the resulting linear phase-magnitude relation, because such 
values are non-realistic based on current knowledge (see Section 
\ref{ssec:phasemagValidation}).

We also imposed as an additional constraint ("criterion 2")
to discard inversion solutions giving rotation 
periods less than 2.4 hours, because we are not looking for asteroids faster 
than the so-called "spin barrier", which characterizes the spin period of  
some asteroids larger than about 300 m in size 
\citep[see, e.g.,][and references therein]{PravecHarris2000, Pravecetal2008}.
Apart from very few possible exceptions, these objects are too small and faint to 
produce at least $25$ acceptable transits. We are aware that we might have used 
a slightly more liberal value for the fastest allowed spin period, but this is not 
expected to increase significantly the number of acceptable spin rate solutions.

Moreover, as mentioned above, we decided to filter out inversion solutions giving
two or more equivalent rotation period determinations. These solutions were 
discarded as ambiguous "criterion 3").

\begin{figure}[t]
     \centering
         \includegraphics[width=0.49\textwidth]{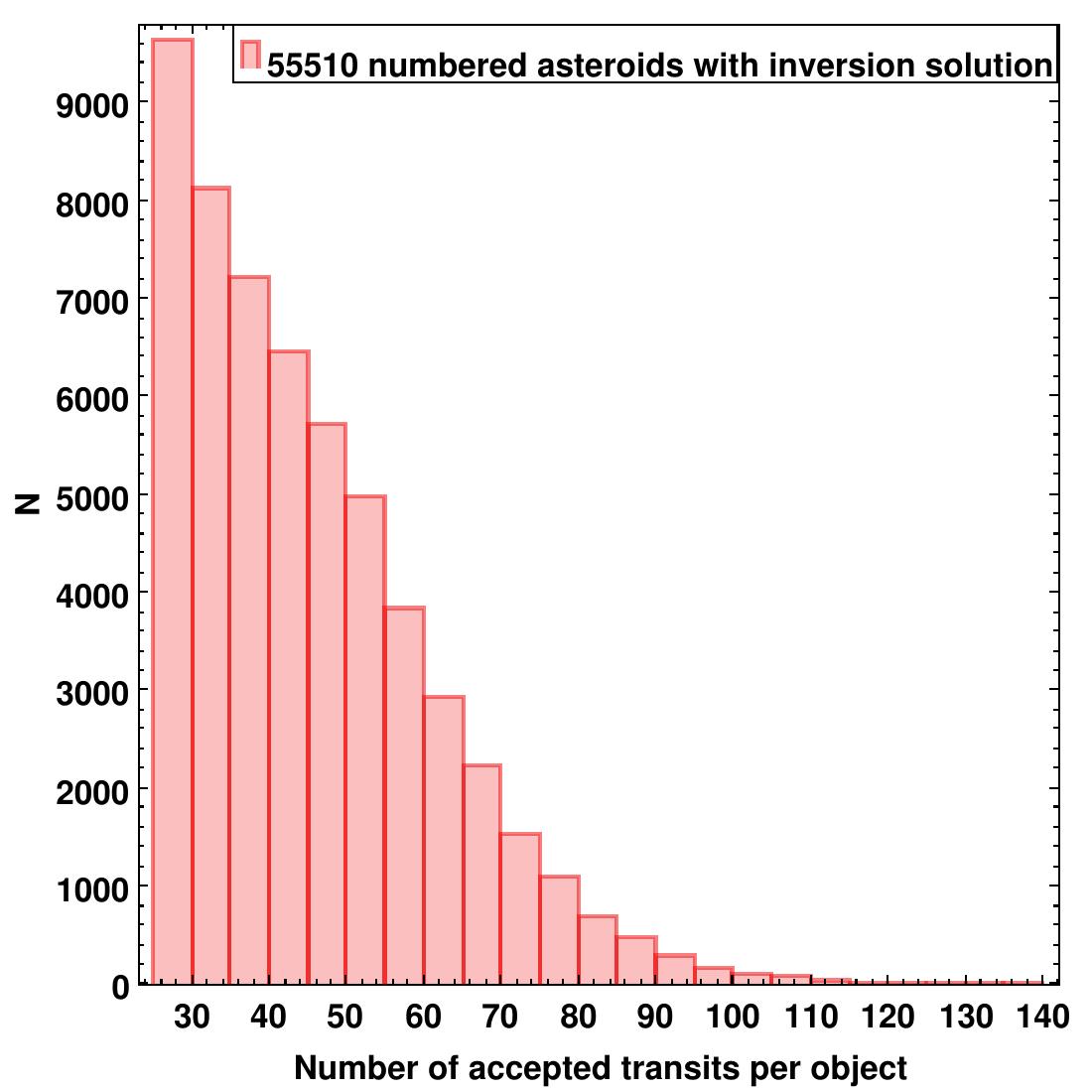} 
         \caption[Histogram of the number of accepted transits for $55510$ numbered asteroids]{Histogram of the number of transits per object for the set of $55510$ numbered asteroids whose photometric inversions have been found to pass the preliminary acceptance filters ("crit 1", "crit 2" , "crit 3") described in the text.}
         \label{fig:histNtrans55510}
\end{figure}

Eventually, the set of numbered SSOs for which we obtained an acceptable 
inversion solution by applying the above criteria, includes $55510$ numbered asteroids. 
The histogram of the number of accepted transits per object for this set of objects is 
shown in Fig.\ref{fig:histNtrans55510}. The histogram 
exhibits a sharply decreasing number of asteroids having increasingly higher 
numbers of accepted transits. This is due to the interplay of different effects. 
On one hand, the trend reflects the fact that the size distribution
of the asteroid population exhibits a wavy power-law trend, smaller objects 
being increasingly more abundant 
\citep[see, for instance,][and references therein]{Bottkeetal2015}. 
Looking at Fig. \ref{fig:histNtrans55510}, we see that small numbers of
accepted transits are dominant in the distribution, and this may be a 
consequence of the abundance of small objects close to the \gaia detection 
limit of $\gmag = 20.7$~mag. For these bodies, the request that 
an object must have at least $25$ accepted transits, each one characterized by 
a nominal error of the apparent magnitude $\leq 0.05$ mag, is severe. Many faint 
objects may not reach the required limit in magnitude uncertainty in a large 
number of their transits across the \gaia field of view.

Brighter asteroids are increasingly less affected by rejection of detected 
transits. The number of accepted transits per object correspondingly increases,
typical values ranging between $30$ and $60$. The existence of asteroids, for which the number of 
accepted transits is even larger, is then mostly determined by orbital 
properties, which may favour frequent detections by \gaia of objects 
that are sufficiently bright to most often satisfy the requirements about the 
magnitude uncertainty.

We stress the fact that it is clear that our algorithm of photometric inversion  
cannot be expected to produce extremely good representations of the measured
magnitudes of any given object at all its epochs of transit in the \gaia
field of view. There are too many simplifications in our model, both in terms of 
the assumed light-scattering properties of the surfaces, and, more importantly,
on the assumed triaxial ellipsoid shapes, which can be exceedingly symmetric. 
This means that the computed magnitudes obtained for any given asteroid cannot be expected to be 
necessarily very close to all the measured ones. The solution residuals $\rho$ of our photometric 
inversion computations are computed as  
\begin{equation}
\rho = \sqrt{\frac{ \sum_1^N [ w_i\,(O_i - C_i)^2 ] }{\sum_1^N w_i}},    
\label{Eqn:8}
\end{equation}
where $i$ runs from $1$ to $N$, the latter being 
the number of available observations of the same object, $O_i$ and $C_i$ are the 
observed and computed magnitudes, respectively, at each epoch of observation, and 
the statistical weight $w_i$ has been chosen to be 
$\rm error(O_i)^{-1}$ for each magnitude measurement.

In this respect, we note that, what is important in the present context 
is the statistical distribution of the $O_i$  values that would be obtained
in repeated measurements of the same transit.
In the real world, however, the distribution of $O_i$ is not observable, because each
single transit refers to a unique, non-repeatable situation.
The provided nominal magnitude errors  are just estimates of the standard deviation of each $O_i$. In general, the expected distribution of $O_i$ could deviate from a standard Gaussian distribution.
This is due to different reasons, including trivially the non-linear transformation from fluxes to magnitudes \citep{Rielloetal21}. Even more important, each resulting magnitude error
depends on the measured apparent magnitude at the epoch
of transit, which can vary significantly, depending on the distances
from the Sun and the observer, and on the illumination conditions (phase angle).
The \textit{a-priori} assumption of a Gaussian distribution of the magnitude fluctuations cannot be demonstrated, therefore it is arbitrary. 
Any choice of the statistical weights $w_i$, including a standard weighted RMS definition, therefore, risks to introduce biases in
the computation of the solution residuals ($\rho$). Our 
abovementioned choice of the statistical weight $w_i$ to be assigned to each transit has been based on the resulting quality of the corresponding inversion solutions for many asteroids, after trying many different options.
Our definition of $w_i$ in Equation \ref{Eqn:8} was also adopted in previous photometric inversion of asteroid magnitudes available in previous
Gaia data releases, including Gaia DR3 data, described by \citet{Cellinoetal2024}.

We remind also that, as explained above, 
both the observed and computed magnitudes in our computations are actually 
differences of magnitude with respect to the value of first measured one.

The closer $\rho$ is to zero, the better, but we cannot \textit{a priori} determine
a unique upper limit of acceptability for its value, because this will be dependent
on the discrepancy between the assumed and the actual shape of each object, on the
variety of observation circumstances, and
also on the capability of our adopted genetic algorithm to converge to a good
solution in each case. Based on the tests described below, values of the residuals 
up to $0.05$ mag will be often
acceptable, whereas much larger values can be diagnostic of bad inversion
solutions or exceedingly large departures of the physical parameters of the
object from those allowed by the inversion algorithm.

\subsection{Validation procedure} \label{ValProc}

Our validation procedure is based on comparisons
of the results obtained using \gaia data with those currently available  
in the literature for many objects. Considering that decades of ground-based photometric 
observations of small bodies have been mostly aimed at obtaining 
good quality lightcurves, we assigned maximum priority to asteroids for which
reliable estimates of the rotation period (in hours) are available
in the literature. In particular, we made use of the Light Curve Data Base 
(LCDB), version 4.0 \citep{WarneretalLCDB}, and of the DAMIT (Database of 
Asteroid Models from Inversion 
Techniques\footnote{\url{https://damit.cuni.cz/projects/damit}}) 
repository \citep{Durechetal2010}, the latter containing also a rich inventory 
of asteroid poles and shapes. In this respect, we note that, in 
evaluating the success of the obtained photometric inversion solutions, we
tend to assign a higher significance to the evaluation of the spin period. The reason is that a very accurate determination of this parameter is crucial to have the possibility to link together photometric measurements obtained at different epochs. The determination of other parameters, including the coordinates of the spin axis ("asteroid pole"), is generally more delicate and uncertain. Looking at the literature, in a relevant fraction of cases, more than a single pole can be assigned to an asteroid, an ambiguity that is related to the general symmetry of the computed or assumed shape model (see
also Sect. \ref{ssec:photinv}).

\subsubsection{Validation against LCDB} \label{LCDB}

The LCDB is one of the most widely-used research tools in the field of asteroid spin
properties. The v4.0 release includes lightcurve 
photometry results for $34\ 967$ targets.

LCDB assigns to each entry on its list of asteroid rotation periods a Quality Code (QC), 
ranging from QC=1 (bad spin period determination) through QC=2 (non-optimal
determination of the rotation period, with possible uncertainties up to 30\%) up 
to QC=3 (very reliable 
period, based on high-quality lightcurves). Among the $55\ 510$ objects for which we 
obtained a preliminarily acceptable inversion solution using \gdr{4} data, 
$15\ 980$ objects have spin properties listed in the LCDB. 

\begin{figure}[ht]
     \centering
         \includegraphics[width=0.49\textwidth]{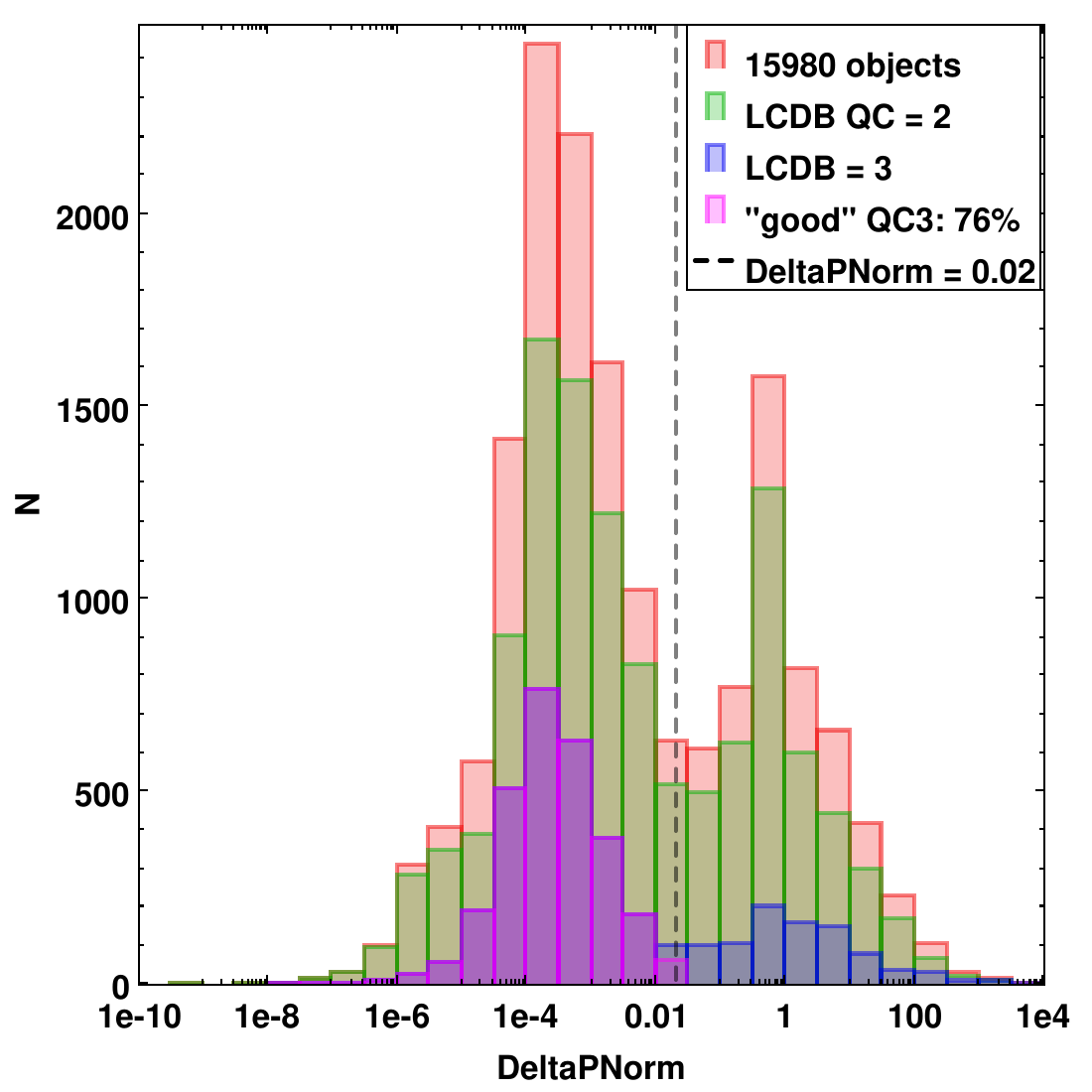}
         \caption[Histogram of the $\Delta PNorm$ parameter for $15980$ asteroids in common with the LCDB]{Histogram of the $\Delta PNorm$ parameter (see text) for the set of $15980$ asteroids in common with the LCDB, whose photometric inversions have been found to pass the preliminary acceptance filters described in the text}
         \label{fig:histdeltapnormLCDB}
\end{figure}

Taking into account that our adopted photometric inversion procedure produces 
rotation periods with a sign, to distinguish between prograde and retrograde 
rotation, whereas LCDB only lists positive periods, we use the following parameter 
to estimate the agreement between the LCDB period and the one obtained for the same 
object in the \gdr{4} processing: 
\begin{equation}
 \Delta PNorm =  \big|\;  \left(\, |P_{DR4}|-P_{LCDB} \right)/P_{LCDB} \,  \big|
\end{equation}
We consider that the values of $\Delta PNorm \leq 0.02$ are diagnostic of a good 
inversion (an exact threshold depends on the duration of the rotation period, and could 
be higher for slow-rotators). 
\figref{fig:histdeltapnormLCDB} shows a histogram of $\Delta PNorm$ for 
asteroids that in the LCDB have quality code QC = 2 or QC = 3. 

Note that objects having LCDB QC=3 are those that can be considered as the most 
important constraints to determine the quality of photometric inversion. 
Unfortunately, the number of 
these objects ($3700$ out of $15\ 980$ shown in Fig. \ref{fig:histdeltapnormLCDB}) 
accounts for only a limited fraction of these LCDB objects. The overall distribution
of $\Delta PNorm$ shown in the figure is remarkable, showing a sharp gap 
separating the regions of good and worse agreement between LCDB and \gdr{4} rotation periods. We note that a large fraction of LCDB QC=2 asteroids are also found to have rotation periods in agreement with those of \gdr{4}.

We also note that objects having $\Delta PNorm = 1$ in 
Fig. \ref{fig:histdeltapnormLCDB} are those for which we compute a rotation period 
twice as long with respect to the listed LCDB value. This may be interpreted, at 
least in some cases, as being due to a brightness variation influenced by surface 
albedo effects and not simply dominated by shape properties alone. A classical 
example is given by the very large (525 km in diameter) asteroid (4)~Vesta, a rare 
case for which a longitude-dependent inhomogeneity in surface 
albedo has been demonstrated by direct \textit{in situ} imaging by the Dawn space probe
\citep[see, for instance,][and references therein]{CellinoetalVesta}. 
In cases like this, we can expect
only one lightcurve maximum and one minimum per rotation, whereas our photometric 
inversion algorithm assumes that the rotational 
modulation, being due entirely to the shape, must have two lightcurve maxima and 
minima per rotation cycle. Therefore, we are not surprised that for Vesta we obtain a 
rotation period which is about twice as 
long as the true value. We note also that a strong peak of 
$\Delta PNorm = 1$ in Fig. \ref{fig:histdeltapnormLCDB}) is clearly visible for LCDB 
objects having QC = 2. This might be related to some errors in the determination of the rotation 
period, for objects whose lightcurves are not of excellent quality.

In the \gdr{4} photometric inversion computations, $30$ `genetic solutions' per
object have been computed, doubling the number used for DR3
\citep{Cellinoetal2024}. In terms of agreement with LCDB asteroids having 
QC = 3, we obtain in \gdr{4} the following results: without any further solution 
filtering, the success rate (defined as a value of $\Delta PNorm \leq  0.02$) is $76$\%. 
By discarding all 
inversion solutions, for which the solution residuals are $\geq0.08$ mag, the 
agreement with the LCDB QC=3 asteroids reaches $83$\%. As a comparison, in \gdr{3},
after defining a more complicated solution filtering, accepting residuals up to $0.05$
mag, but including conditions on
the resulting latitude of the pole and on the $b/a$ axial ratio, the agreement with 
LCDB turned out to be no more than $84$\% \citep{Cellinoetal2024}.

We note that a filter on the solution residuals is certainly justified, 
because it is based on the idea that large residuals of the 
inversion solution may well be diagnostic of computation problems.
Moreover, small numbers of acceptable transits make the photometric 
inversion computation more uncertain, due to a smaller number of magnitude 
constraints for the computation of the inversion solution. In this 
respect, we note that the final \gaia data release (\gdr{5}), expected
around 2030, will include about twice the number of recorded observations per 
object compared to \gdr{4}.

\subsubsection{Validation against DAMIT} \label{DAMIT}

DAMIT is a database of three-dimensional asteroid models derived using 
lightcurve inversion techniques, combined with input from different observing
techniques, in some cases. The DAMIT solutions include computation of 
three-dimensional shape for each object. In other words, the DAMIT solutions are not 
based on any \textit{a priori} assumption of a shape model, 
and are generally thought to be of the highest possible quality. 

Note that the DAMIT data-base is in continuous evolution, as new data and inversion solutions obtained by different authors become available. In this respect, we note that the photometric inversion of \gdr{3} data published by \citet{Cellinoetal2024}, as far as we have checked, are not mentioned in the notes associated to each asteroid model available on the current version of the DAMIT web interface. On the other hand, \gdr{3} data were used 
in the paper by \citet{DurechHanus23}, which is quoted 
as one of the sources of the current DAMIT model solutions. 
The solutions computed by \citet{DurechHanus23} are independent from those by \citet{Cellinoetal2024}, though often not very different. Therefore, we think that the new \gdr{4} inversion results can be safely compared with current DAMIT models, which are mutually independent even in cases in which the latter were computed taking also into account \gdr{3} data. It should be considered that the \gdr{4} catalogue includes a much larger number of photometric measurements with respect to \gdr{3}. Moreover, \gdr{4} 
inversion solutions are not a simple repetition of previous \citet{Cellinoetal2024} results, because the choice to increase the number of genetic inversion attempts (see section \ref{ssec:photinv}) has in many cases led to non-negligible changes of the solutions. Having said so, it is clearly possible that for several asteroids already observed in \gdr{3}, the DAMIT and \gdr{4} photometric inversion solutions could turn out to be in good agreement, but we do not see this as an important bias affecting the results of the overall comparison procedure.
 
\begin{figure}[ht]
     \centering
         \includegraphics[width=0.49\textwidth]{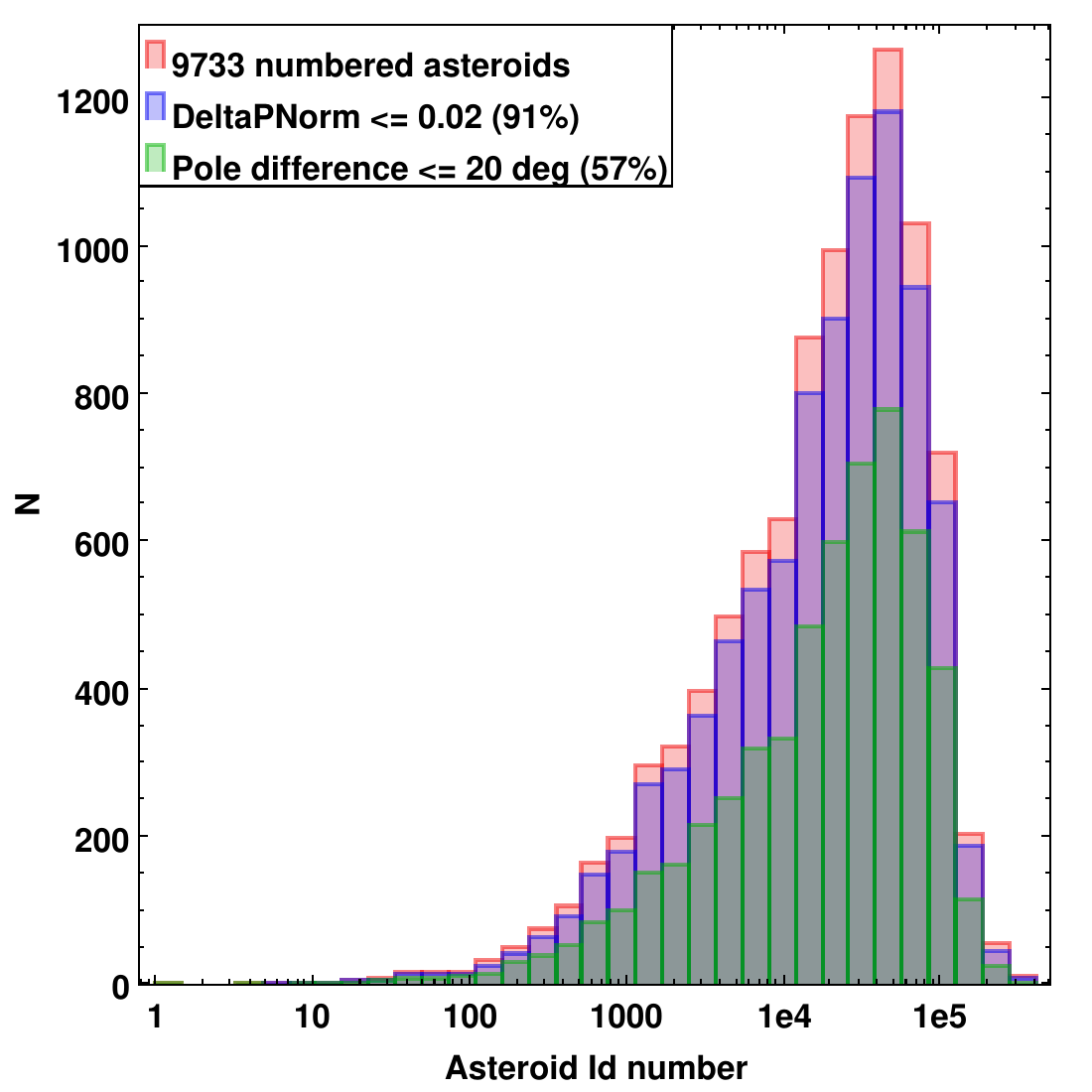}
         \caption[Histogram of the identification number (Id) of objects for DAMIT sample]{Histogram of the identification number (Id) of objects for the sample of 9733 asteroids in common with the DAMIT repository.}
         \label{fig:HistDAMITsample}
\end{figure}

The sample of asteroids in common between DAMIT and the results of \gdr{4}  
inversion computations includes $9733$ objects. This number is much larger
than the number of LCDB asteroids having a quality code $QC=3$. 
Fig. \ref{fig:HistDAMITsample} shows a histogram of the identification numbers of 
the objects for the whole sample. One should take into account that asteroids having
highest identification numbers are generally fainter (and smaller in size), having
orbits accurately determined (what leads to the assignment of a definitive  
identification number) in increasingly more recent times.
The general trend shows a steady increase of the number of objects having 
increasingly higher identification number, until a maximum around identification 
number $40000$, followed by a decline due to the fact 
that, after this limit, fainter asteroids tend to produce decreasing numbers of 
accepted transits on the \gaia field of view. In addition, the same figure also 
summarizes the general results of some major properties of this \gdr{4} vs. DAMIT 
comparison. In particular, it shows the
fraction (in \%) of the objects displaying a very good agreement in terms of 
computation of the spin period, and in terms of computed orientation 
of the asteroid spin axis, too.

\begin{figure}[t]
     \centering
         \includegraphics[width=0.49\textwidth]{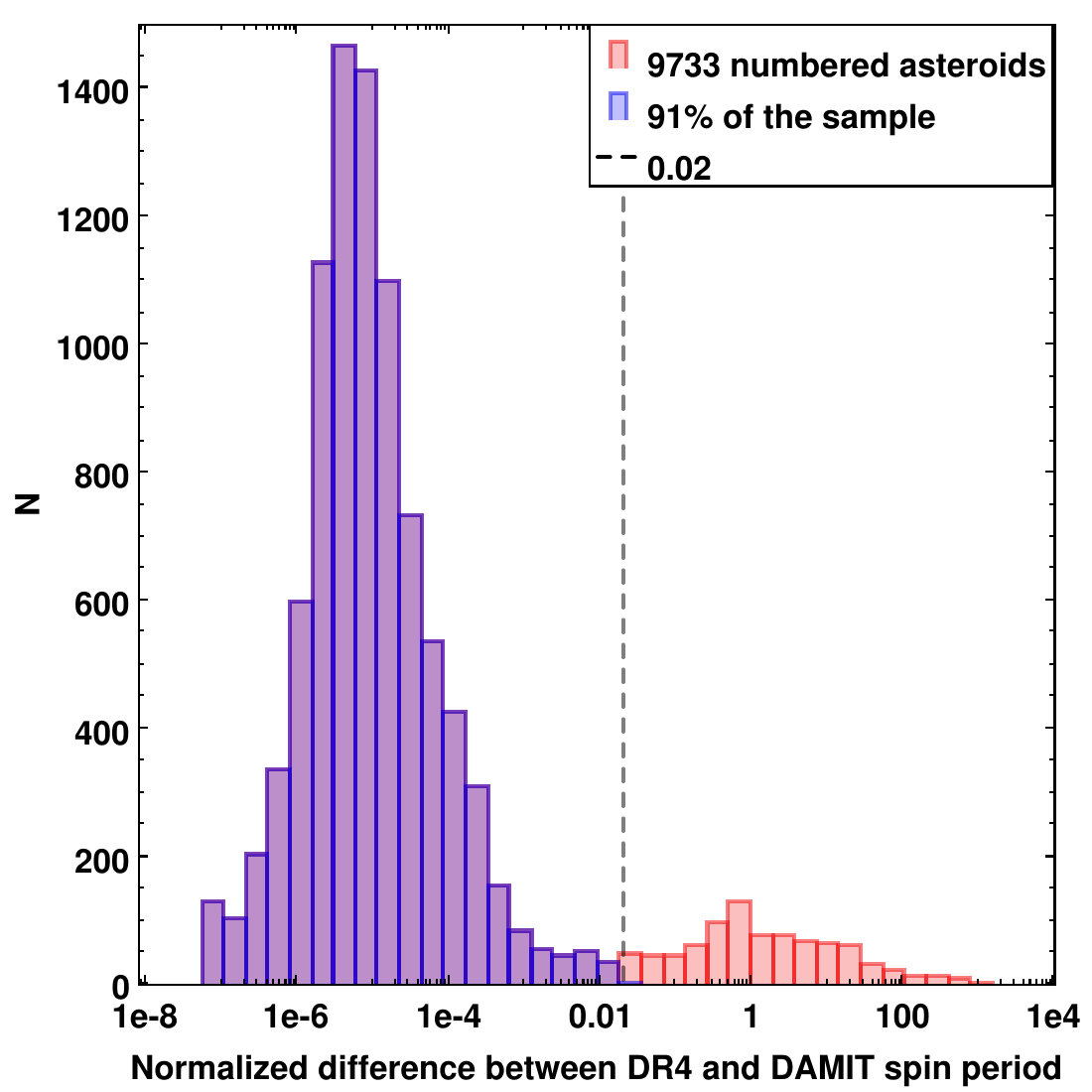}
         \caption[Histogram of the $\Delta PNorm_{DAMIT}$ parameter for a sample of $9733$ DAMIT asteroids]{Histogram of the $\Delta PNorm_{DAMIT}$ parameter for a set of $9733$  Gaia-inverted asteroids in common with the DAMIT repository (see text).}
         \label{fig:histdeltapnormDAMIT}
\end{figure}

The comparison of the determination of the spin period is shown in details 
in Fig. \ref{fig:histdeltapnormDAMIT}. DAMIT follows the convention to 
always express the rotation period as a positive number, but the coordinates of
the corresponding pole axis orientation are allowed to assign negative values to 
the ecliptic latitude of the pole. In \gdr{4}, in contrast, the photometry 
inversion results is always expressed by assigning to
the latitude of the pole a positive number, but assigning a negative value to 
the spin period, whenever the sense of rotation is retrograde (corresponding to 
the DAMIT cases for which the latitude of the pole is negative).
In order to quantify the comparison of \gdr{4} photometric inversions with 
DAMIT results for the $9733$ objects in common, we use therefore a slightly 
modified version of the $\Delta PNorm$ parameter previously adopted in the case
of comparisons with the LCDB, but taking into account that the DAMIT spin period can be expressed as a negative value:
\begin{equation}
\Delta PNorm_{DAMIT} = \Big| \; \Bigl(\, |P_{\gdr{4}}| - |P_{DAMIT}| \Bigr) \  / \  |P_{DAMIT}| \; \Big|. 
\end{equation}

Figure \ref{fig:histdeltapnormDAMIT} shows the resulting histogram of the 
normalized difference of rotation period. It can be seen that the agreement with DAMIT 
turns out to be much better than in the case of LCDB previously shown in 
Fig. \ref{fig:histdeltapnormLCDB}. In the comparison with DAMIT, $91$\% of
the sample exhibit values of $\Delta PNorm_{DAMIT} \le 0.02$. Such an agreement
is worth of notice, taking also into account the greater size of this sample 
($9733$ objects) with 
respect to the LCDB QC=3 sample. Moreover, no filter on the produced inversion 
solutions has been imposed, meaning that the agreement with DAMIT would be 
actually even better if we imposed some upper limit to
the solution residuals of the \gaia solution, such as being less than some very
high value, indicating \textit{per se} that the inversion 
has probably been unsuccessful. As an example, we have verified that, if one 
removes all the inversion solutions giving residuals $\ge 0.08$, the fraction of
objects for which $\Delta PNorm_{DAMIT} \leq 0.02$ becomes $94$\%.

\begin{figure}[t]
     \centering
         \includegraphics[width=0.49\textwidth]{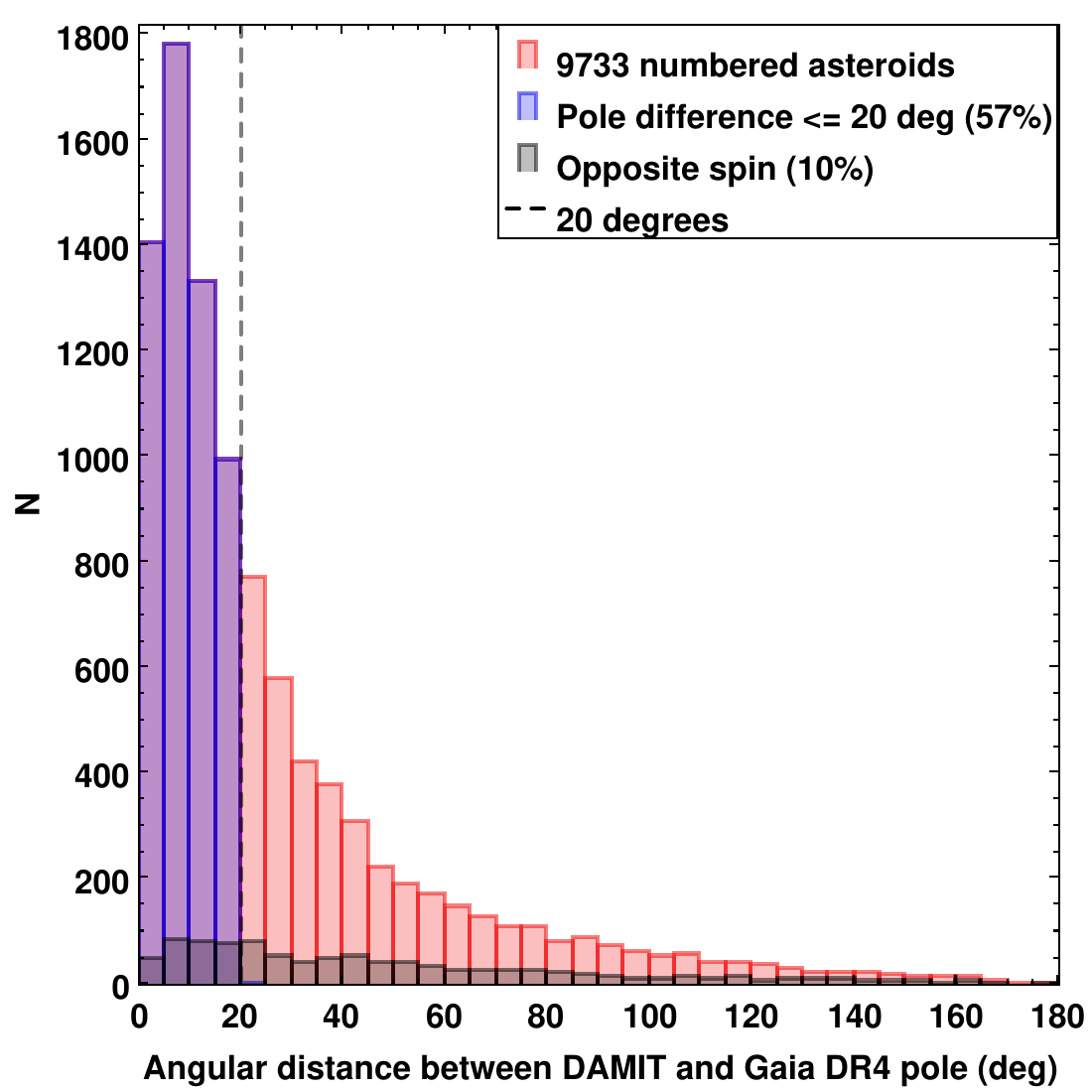}
         \caption[Histogram of the pole difference between DAMIT and Gaia inversions for a sample of $9733$ asteroids]{Histogram of the difference in deg between DAMIT pole and Gaia-computed pole for a set of $9733$ asteroids in common with the DAMIT repository.}
         \label{fig:histdiffpole}
\end{figure}

The situation seems to be quite encouraging also in terms of the determination 
of the ecliptic coordinates of the spin axis. A direct comparison with DAMIT 
poles is shown in Fig. \ref{fig:histdiffpole}, showing for each asteroid the 
resulting difference, expressed in degrees on the celestial sphere, 
between the \gdr{4} and the DAMIT pole coordinate determinations.

As already noted in previous Sections, in many cases, 
an ambiguity in the determination of a pole solution is found by 
different techniques of photometric inversion. This means that in many cases (including DAMIT and the \gdr{4}), 
more than one possible pole solution corresponding to a unique spin period
is found for the same object. In the case of \gdr{4} results, we accept no more than two possible solutions for the pole coordinates corresponding to the same period (here "same period" means period solutions differing by no more than 0.0015 hours). The comparison of these pole solutions with a single, or possibly multiple DAMIT pole solution, whenever they exist, is done by simply 
selecting those which turn out to be closest. We note also that in the published table 
of the results of \gdr{4} photometric inversions, we publish in any case both 
possible pole solutions when they exist, because both of them are equivalent in terms of solution residuals.

Based on the adopted way to compare \gdr{4} and DAMIT pole solutions, 
the fraction
of objects having a pole difference $\le 20^\circ$ reaches $57$\%. Figure  
\ref{fig:histdiffpole} shows also that the total fraction of objects found to 
have opposite sense of rotation, is no larger than $10$\%. These 
results are very encouraging, because the \gaia inversion solutions adopt a very
simplistic shape model, whereas DAMIT shape models are based on a much more 
flexible approach, being not chosen \textit{a priori}, but derived from the 
available data. 

\begin{figure}[t]
     \centering
         \includegraphics[width=0.49\textwidth]{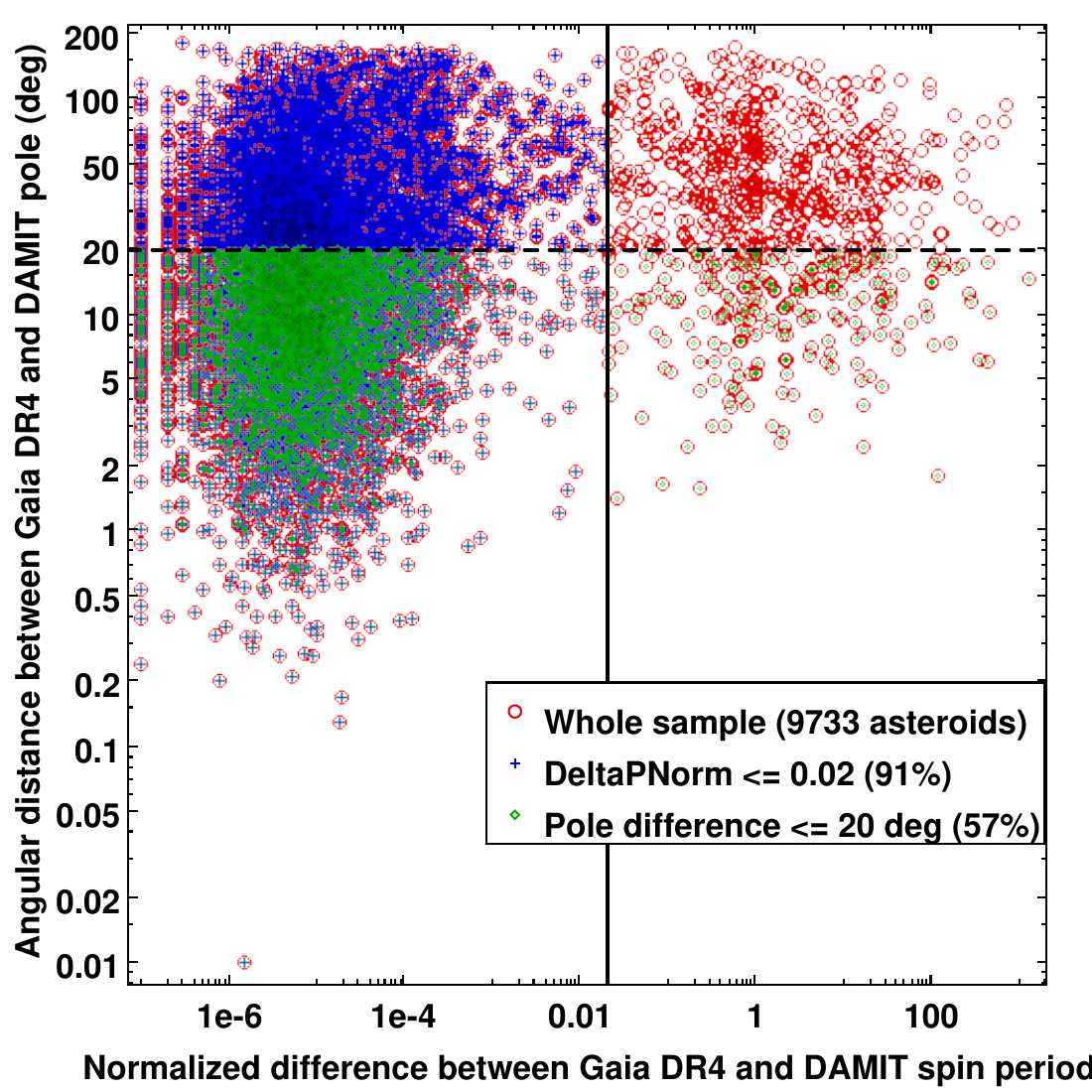}
         \caption[Gaia - DAMIT pole difference vs DeltaPNorm]{Gaia - DAMIT pole distance  vs. computed $\Delta PNorm$ for the set of $9733$ asteroids in common with the DAMIT repository.}
         \label{fig:PoleDiffvsDeltaPNorm}
\end{figure}

Fig. \ref{fig:PoleDiffvsDeltaPNorm} shows a plot of the difference in the
pole determination with respect to DAMIT as a function of the $\Delta 
PNORM_{DAMIT}$ parameter. This is also 
interesting in several respects. It shows that there are non-negligible numbers of 
objects (marked by green symbols in the figure) for which the 
computed pole is within $20^\circ$ from the DAMIT pole, but the normalized 
difference of spin period 
is not excellent, being larger than $0.02$. In this respect, we note that the 
chosen value of $\Delta PNorm = 0.02$ to define a good agreement in the 
determination of the rotation period can be in some cases overly pessimistic, in 
particular for slow rotators, with rotation periods longer than some tens of hours.
Fig. \ref{fig:PoleDiffvsDeltaPNorm} shows also the existence of many asteroids
for which the rotation period is in good agreement with DAMIT, but with some 
relevant difference of the pole orientation with respect to the DAMIT pole. This 
means that 
the $91$\% agreement between \gdr{4} and DAMIT rotation periods certainly includes 
objects showing a fairly poor agreement in terms of the determination of the rotation
pole. This is not unexpected, because the determination of the pole orientation 
can be more affected by uncertainties due
to the adopted choice of the shape model. 
Finally, assuming that the DAMIT solutions are always correct, the
existence of asteroids for which there is a strong disagreement with DAMIT both in
terms of rotation period and in terms of the orientation of the pole, can be 
considered as being due to failures of the photometric inversion computation.
On the other hand, the results described in this section look sufficiently
good to justify the adopted approach. Moreover, looking into the future, we can
reasonably expect further improvements, due to the fact that the number of
photometric measurements per object will be much higher in \gdr{5}.

\subsubsection{Shapes}

\begin{figure}[t]
     \centering
         \includegraphics[width=0.49\textwidth]{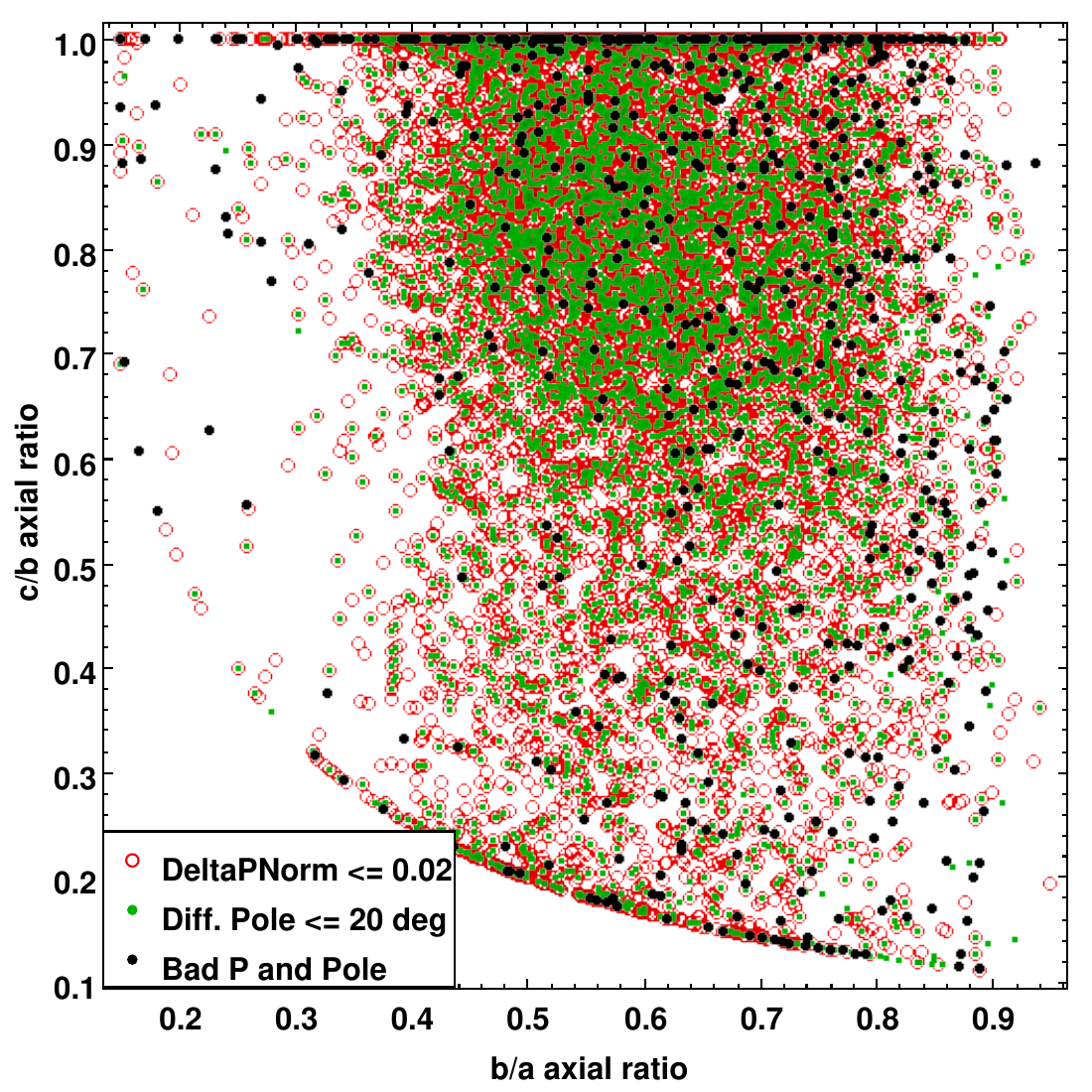}
         \caption{c/b vs. b/a axial ratios for the \gdr{4} photometric inversion solutions of $9733$ asteroids in common with DAMIT.}
         \label{fig:Shapes}
\end{figure}
The determination of the general shapes of the objects, described by the axial 
ratios of the assumed triaxial ellipsoid shapes is not the main goal
of \gdr{4} photometric inversion attempts. The reason is that it is clear that 
the adopted shape model is overly simplistic. Moreover, a detailed comparison
with DAMIT models is not immediate, since the DAMIT-derived shape models 
are much more complicated than simple triaxial asteroids. On the other hand, an 
analysis of the resulting axial ratios can be useful, as a further check to
verify that the obtained solutions are not exceedingly unrealistic.
Fig. \ref{fig:Shapes} shows, for the sample of $9733$ asteroids in common
with DAMIT, a plot of the obtained $c/b$ vs. $b/a$ axial ratios. This figure shows
that the large majority of the sample, corresponding to the $91$\%,
for which a good agreement with the DAMIT period solutions has been found, 
tends to concentrate in a region of the plot covering an interval of $b/a$ between 
about $0.4$ and $0.85$, with $c/b$ more concentrate on values larger than $0.5$. These 
objects tend also to exhibit poles in good agreement with the DAMIT values. On the 
other hand, the $c/b$ values cover in general the whole range between about $0.2$ and 
$1.0$, showing rather good agreement with the
DAMIT rotation periods.  The region characterized by $b/a \leq 0.4$ is noticeably depleted,
and the same is true for values of $b/a$ larger than $0.9$. 
In general terms, the results of \gdr{4} inversions suggest moderately elongated 
shapes. We also note that the inversion algorithm does not accept solution with
$b/a < 0.15$, and also imposes $c/a \leq b/a$. These constraints are clearly
visible in Fig. \ref{fig:Shapes}. 
Interestingly enough, the figure displays also with black symbols the axial
ratios of objects found to be in disagreement with DAMIT, both in terms of
spin period and in terms of pole orientation. It is easy to see that there
is a strong concentration of black dots for values of $c/b = 1.0$ and 
$c/b < 0.3$, the latter corresponding to very elongated shapes. Triaxial shapes 
having $c \approx b$ show a moderate range of corresponding magnitudes in a variety
of observing circumstances, and are difficult to invert. This can explain the overall
distribution of black symbols (mostly corresponding to bad inversion solutions) in 
Fig.\ref{fig:Shapes}. The same is true for shapes having $b/a \approx 1$ 
(oblate spheroids). The relative shortage of extremely elongated  
shapes, on the other hand, means that the \gdr{4} photometric inversions tend
to be reasonable, because object shapes close to disks or cigar-like, though 
known to exist, are not very abundant among sizeable asteroids in the asteroid 
belt, according to current understanding, also based, recently, on stellar occultation
observations.

\begin{figure}[t]
     \centering
         \includegraphics[width=0.49\textwidth]{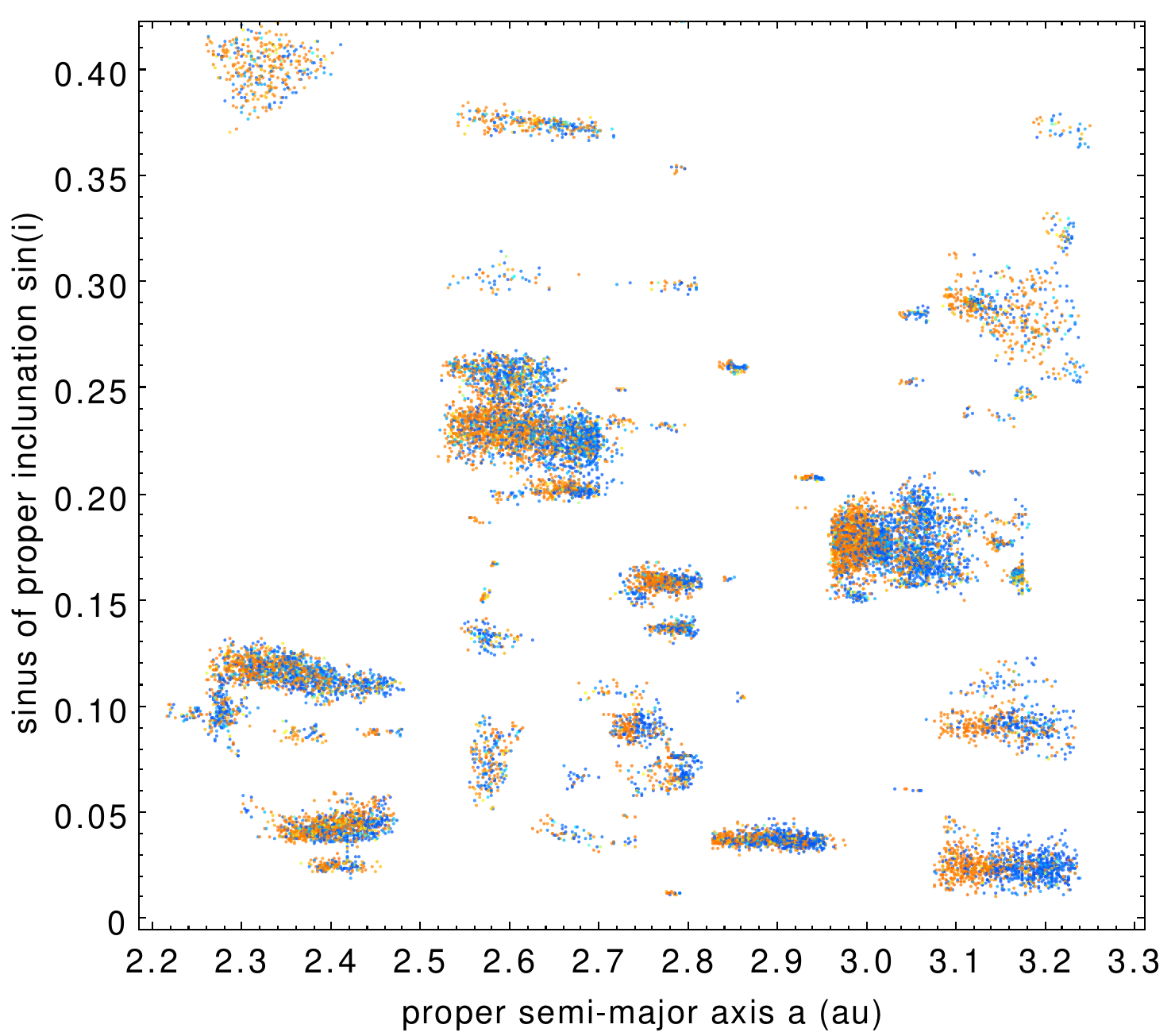}
         \caption[Proper semi-major axis - sine of proper inclination plot]{proper semi-major axis - sine of proper inclination plot for members of asteroid families according to \citet{Milanietal14}.  Blue symbols are used to mark objects for which a prograde sense of rotation has been computed, whereas orange symbols are used for objects found to have a retrograde sense of rotation.} 
         \label{fig:asini}
\end{figure}

\subsection{Family-based test of sense of rotation}\label{ssec:famiglie}

We present here a test of the sense of rotation resulting from \gdr{4} photometric 
inversions. This kind of test was already included in the previous 
paper about \gdr{3} asteroid photometric data by \citet{Cellinoetal2024}, but 
based on a more limited number of photometric inversions.

Figure \ref{fig:asini} shows the plots of sine of proper inclination vs. proper semi-major 
axis for all the asteroids found to be family members according to
the algorithms of family identification adopted by \citet{Milanietal14}, 
including recent updates of the proper elements data base available on the
Astdys web site\footnote{https://newton.spacedys.com/astdys2/index.php?pc=5}. In 
this figure, 
family members for which we have a \gdr{4} photometric inversion are ploted using blue and
orange symbols to identify objects found to have a prograde and retrograde sense of
rotation, respectively. In spite of a general overlapping of different families 
in the proper element space, which tends to blur the overall trend, the 
figure shows a clear trend of the members of the same family to split according 
to the sense of rotation. Those having prograde spin (blue points) tend to be 
found close to the border at larger semi-major axis values of each family,  
whereas retrograde rotators tend to occupy the family borders at 
smaller semi-major axis. 
This general behaviour is in 
general agreement with expectations based on the orbital evolution of relatively 
small asteroids (up to some km in size) for which the diurnal Yarkovsky effect  
\citep[see, for instance][and references therein]{Bottketal06} is important. This 
mechanism produces a progressive increase of
semi-major axis for the orbits of objects having
a prograde rotation, and the opposite for objects having a retrograde rotation.
The observed relation between the semi-major axis and the sense of rotation  of family 
members constitutes further, though indirect evidence of the fact that 
the photometric inversion of \gaia data carried out for \gdr{4} produced
credible results, confirming previous results obtained by both
\citet{Hanusetal23} and \citet{Cellinoetal2024}.

\subsection{Filtering and flagging step}\label{Filtering and flagging step}

In order to summarize more concisely some properties of the output of each computed
photometric inversion, it has been decided to associate to each inversion solution 
some information, synthetically expressed by means of a byte, namely a unit of digital 
information whose value is given by a set of seven bits, each one being based on
some properties of the computed photometric inversion. The field 
\texttt{phot\_inversion\_flags}
present in the table \texttt{sso\_source} contains this information. This byte is initially 
set to zero, by assigning to each of the seven bits a null value. The value of each bit may change according to some criteria summarized in Table \ref{table:bitMeaning}.

\begin{table}[h]
    \caption{Rule for the assignment of different bit values according to 
    different outcomes of the photometric inversion computation.}
    \centering
    \begin{tabular}{ll}
       Bit 0 = 1 & Insufficient number of transits: inversion failure \\
       Bit 1 = 2 & Ambiguous spin period solution: inversion failure\\
       Bit 2 = 4 & Unacceptable phase-mag slope: inversion failure \\
       Bit 3 = 8 & Inversion solution residuals $> 0.05$ mag \\
       Bit 4 = 16 & Spin period $< 3)$ hours or $> 500$ hours \\
       Bit 5 = 32 & b/a axial ratio $> 0.90$ \\
       Bit 6 = 64 & b/a axial ratio $< 0.30$ \\
    \end{tabular}
    \label{table:bitMeaning}
\end{table}
According to the adopted criteria, some of the bits are not set whenever the
photometric inversion aborts because it violates one of the three rejection criteria 
mentioned in Section \ref{CriteriaAssumptions}. As an example,
after an initialization of each bit to zero, in the case that more than 
one equivalent solution is found for a given object, its associated bits
will take the values of $00000010$ (the corresponding byte value being $2$), 
whereas, for an acceptable solution with
a spin period shorter than $3$ hours and $b/a > 0.90$, the corresponding 
value of the bits will be $0110000$ (the byte assuming the value of $48$). In other words, bits 0, 1, and 2 inform the reader about the main reason why no inversion solution was found to be acceptable, while, in case of a successful inversion, some of its properties can be made easily clear to the readers by looking at the values of the bits from 3 to 6. In particular, bit 3 puts a caveat about an inversion solution characterized by relatively high residuals, bit 4 stresses the presence of very rapid or very slow rotation, while bits 5 and 6 provide generic information about the resulting triaxial ellipsoid fit of the shape.
Finally, note that for some asteroids listed in the table \texttt{sso\_source}, both the 
above-mentioned byte may be found to be set to zero, while no photometric inversion solution is listed. This will happen for all the objects that were not \textit{a priori} taken in consideration for a photometric analysis, due to any reason (including asteroids lacking any photometric measurement). 

\subsubsection{Some problems for a few recorded magnitudes} \label{ssec:Somemagnitudeproblems}

A short time before the finalization of \gdr{4}, there has been the discovery of
the existence of rare cases of asteroids for which, due to still unknown
reasons, one of the reduced magnitudes used as an input for the photometric inversion 
computation was found to show a huge difference with respect to all other magnitudes 
recorded for the same object. The most notable case was that of (18) Melpomene. One
of the magnitudes used for this asteroid was found to differ by two magnitudes
with respect to the other recorded magnitudes for this object. The inversion 
solution for Melpomene turned out to be wrong, by comparison with LCDB and 
DAMIT. After removing this single aberrant magnitude, however, the inversion solution 
was found to be correct. Unfortunately, in the \gdr{4} catalog the wrong inversion 
solution is reported, since the time to make the necessary modifications was too short. Another similar case was later found to affect the photometric inversion of (433) Eros.

In this respect, we do expect that magnitude offsets 
corresponding to different observing circumstances for the same asteroid observed at different epochs
in different illumination conditions
must exist, mainly for objects having strongly elongated shapes (see also Section \ref{ssec:phaseang}), but it 
is unlikely that this might produce single cases of extremely discrepant photometric measurements.

Based on the existence of the two cases of Melpomene and Eros, in any case, we did an extensive search 
for other asteroids possibly affected by the same problem. We analysed all those for which at least 25 
accepted transits were available. We first computed a spline (of degree $2$), then computed for each asteroid
the RMS between the actual and the interpolated 
photometry at all recorded epochs (sorted according to increasing phase angle). Whenever the RMS was found to be 
$> 1.5$ mag, we considered the recorded magnitude for that epoch photometry as a possible outlier.
According to this test, only 0.09\% of the whole 
inverted asteroids data-set, namely about $50$ objects out of $55\ 510$, turned out to be affected by the possible presence of an interloper among the epoch photometry data.

This search for aberrant magnitudes brought also some further confirmation that the
adopted method of photometric inversion is rather robust, because in some cases a 
correct inversion solution was found in spite of the presence of relevant magnitude discrepancies in
the recorded data. In other cases, we did not have an acceptable inversion solution, but we cannot demonstrate
that this was a consequence of suspicious recorded transits. 

Based on the above considerations, we conclude that the presence of aberrant 
magnitudes in a very limited number of asteroids, in addition to a couple of proven cases, is not critical, 
although it is clear the users should be aware of the existence of this problem. As for possible
explanations, it is possible that in very few cases some single photometric measurement might have 
been erroneously assigned to a wrong object.
Looking towards \gdr{5}, a complete elimination of this problem has a high
priority, and work is already in progress to achieve this goal. 

\begin{table}[!ht]
  \caption[Rotational parameters and taxonomic classes of (21)~Lutetia and (2867)~\v{S}teins]
    {Rotation period ($P$, in hours), ecliptic longitude
      and latitude of the pole ($\lambda$ and $\beta$, in degrees),
      and Tholen taxonomic class \citep{1984PhDT.........3T} for the asteroids
      (21)~Lutetia and (2867)~\v{S}teins.$^a$ }
\begin{center}
\begin{tabular}{ccc}
\hline\hline
                                 & (21)~Lutetia           & (2867)~\v{S}teins \\ 
\hline 
$P$                           & 8.168271(1)           & 6.04681(2) \\ 
$\lambda$, $\beta$ & 52(1), -8(1)            & I: 94(5), -85(5)\\ 
                                 &                               & II: 142(5), -83(5) \\
Class                        & M                            & E \\        
\hline
\end{tabular}
\end{center}
$^a$ Numbers in parentheses depict the published uncertainty in 
    units of the last digit shown. For \v{S}teins, there are two possible pole solutions
    (Cases I-II).
    
\label{tab:cu4sso_LutetiaSteins} 
\end{table}

\begin{figure*}[!ht] 
\begin{center}
{{\includegraphics[width=60mm]{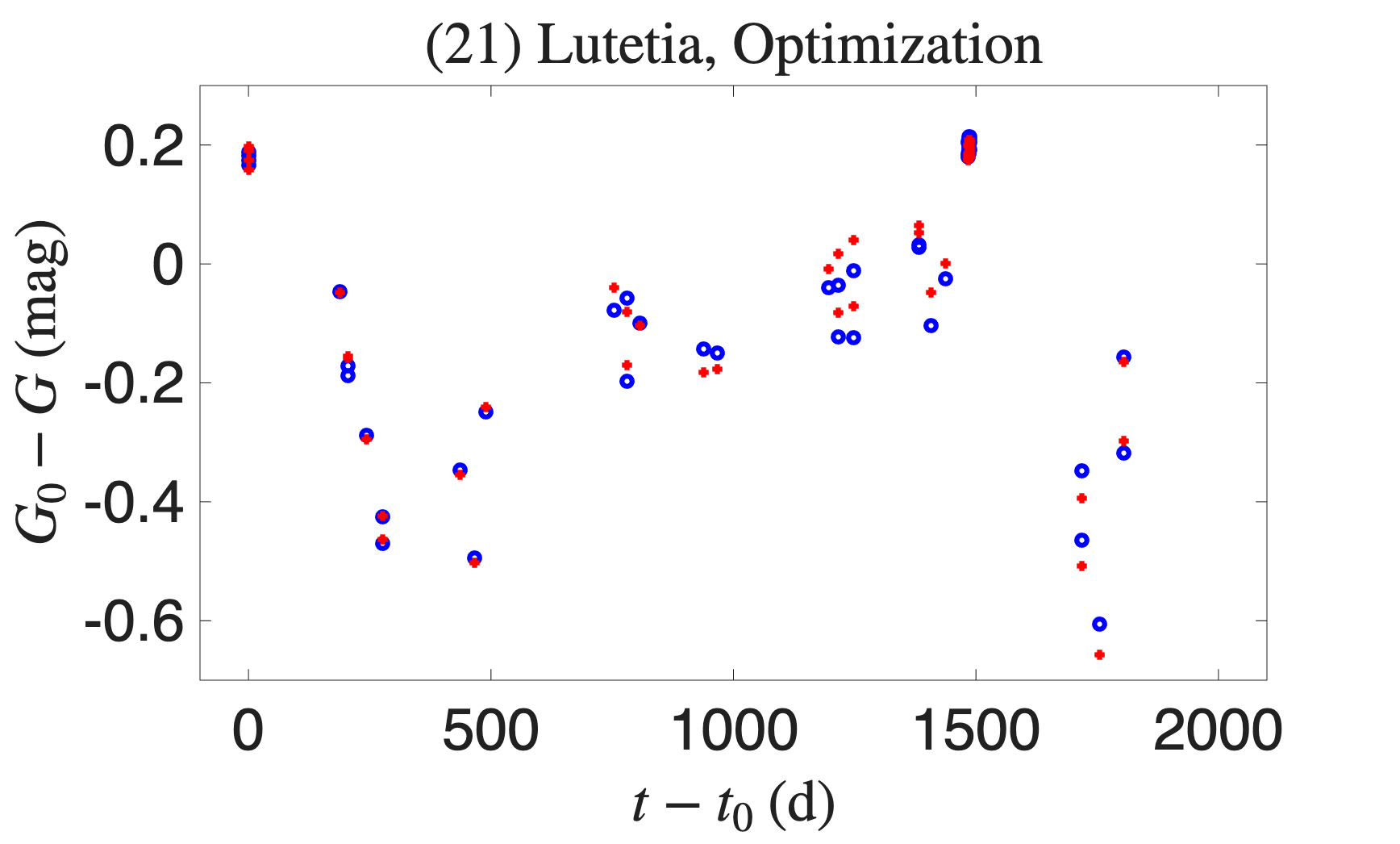}}
 {\includegraphics[width=60mm]{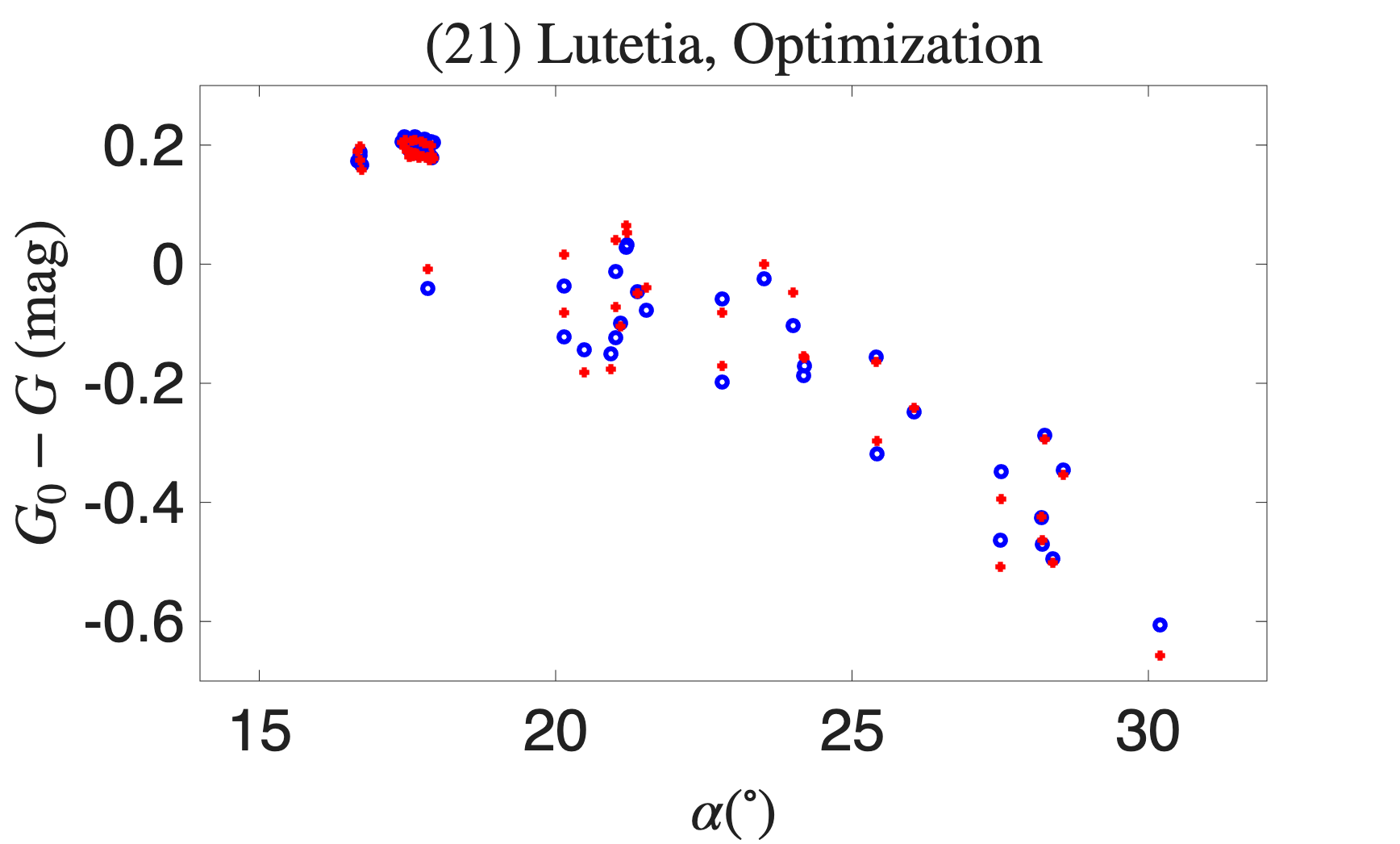}}
 {\includegraphics[width=60mm]{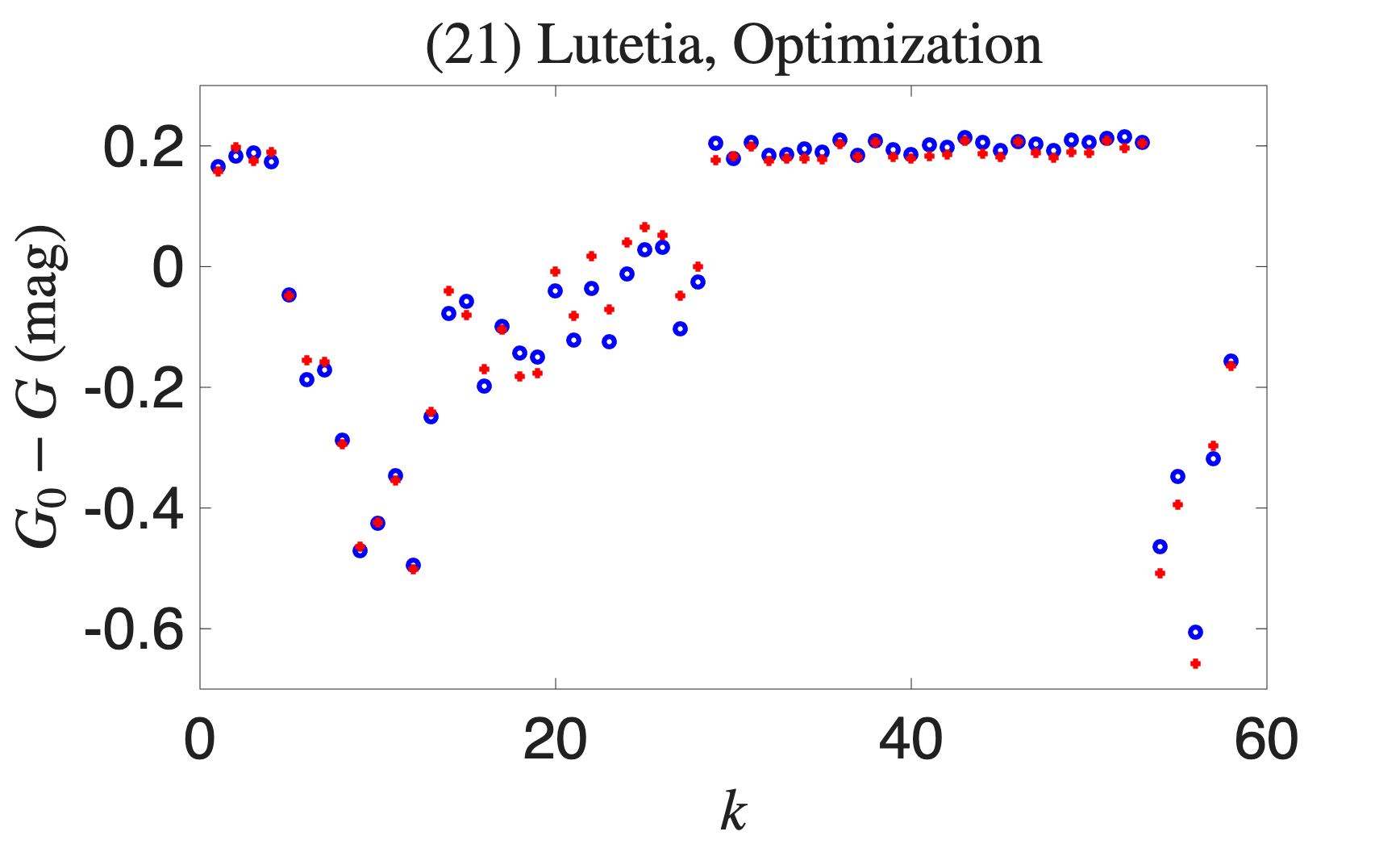}}}
\end{center}
\begin{center}
{{\includegraphics[width=60mm]{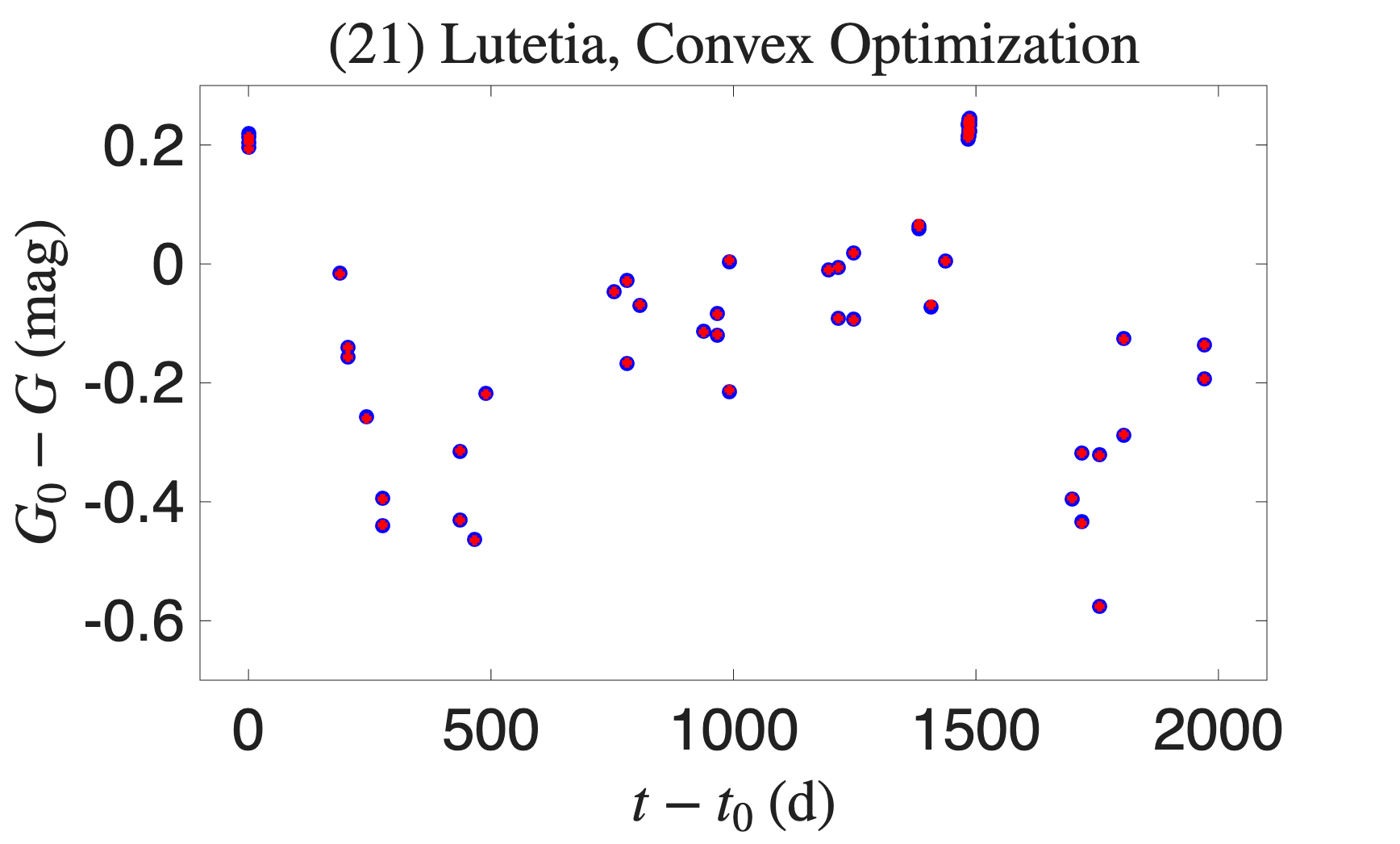}}
 {\includegraphics[width=60mm]{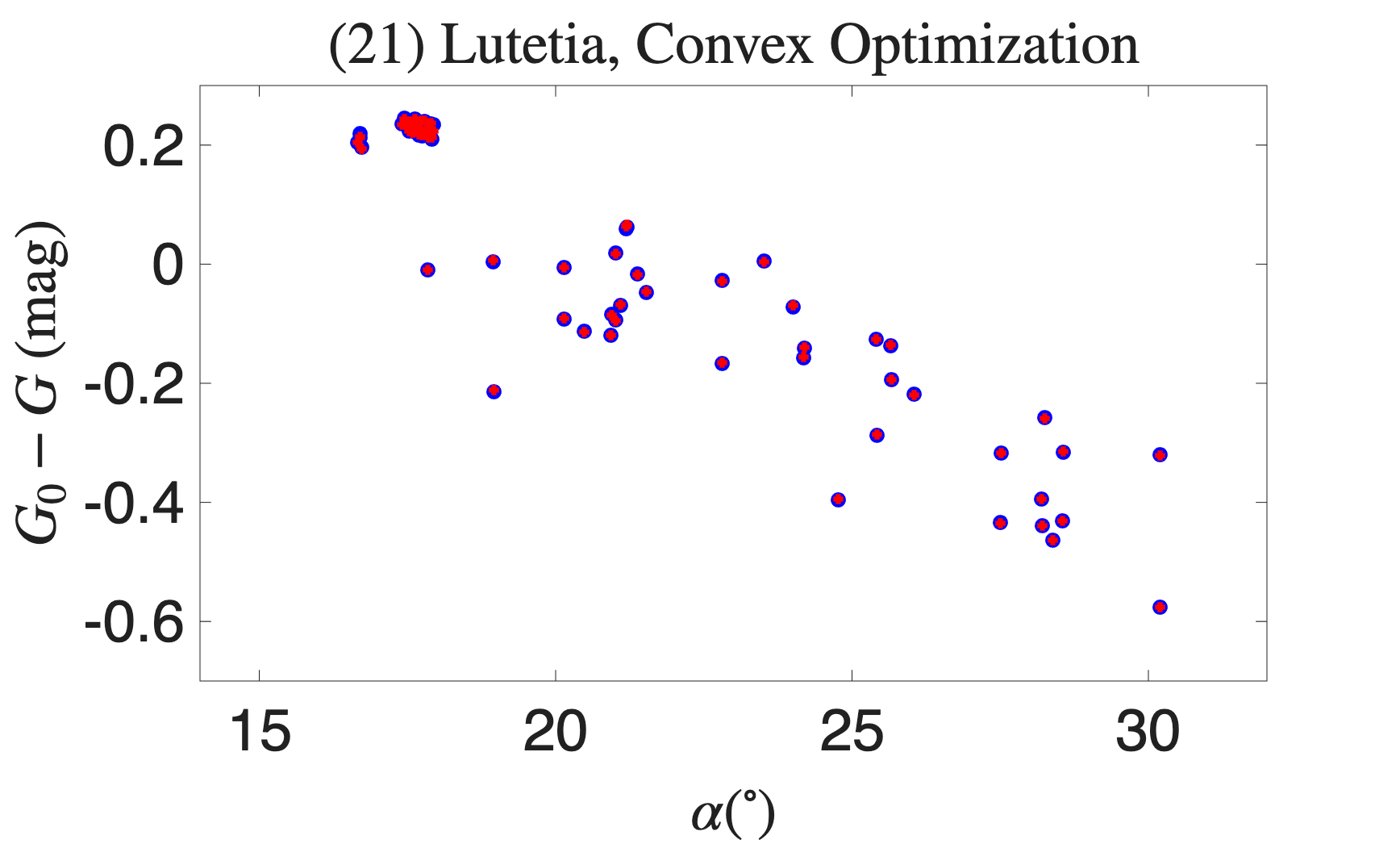}}
 {\includegraphics[width=60mm]{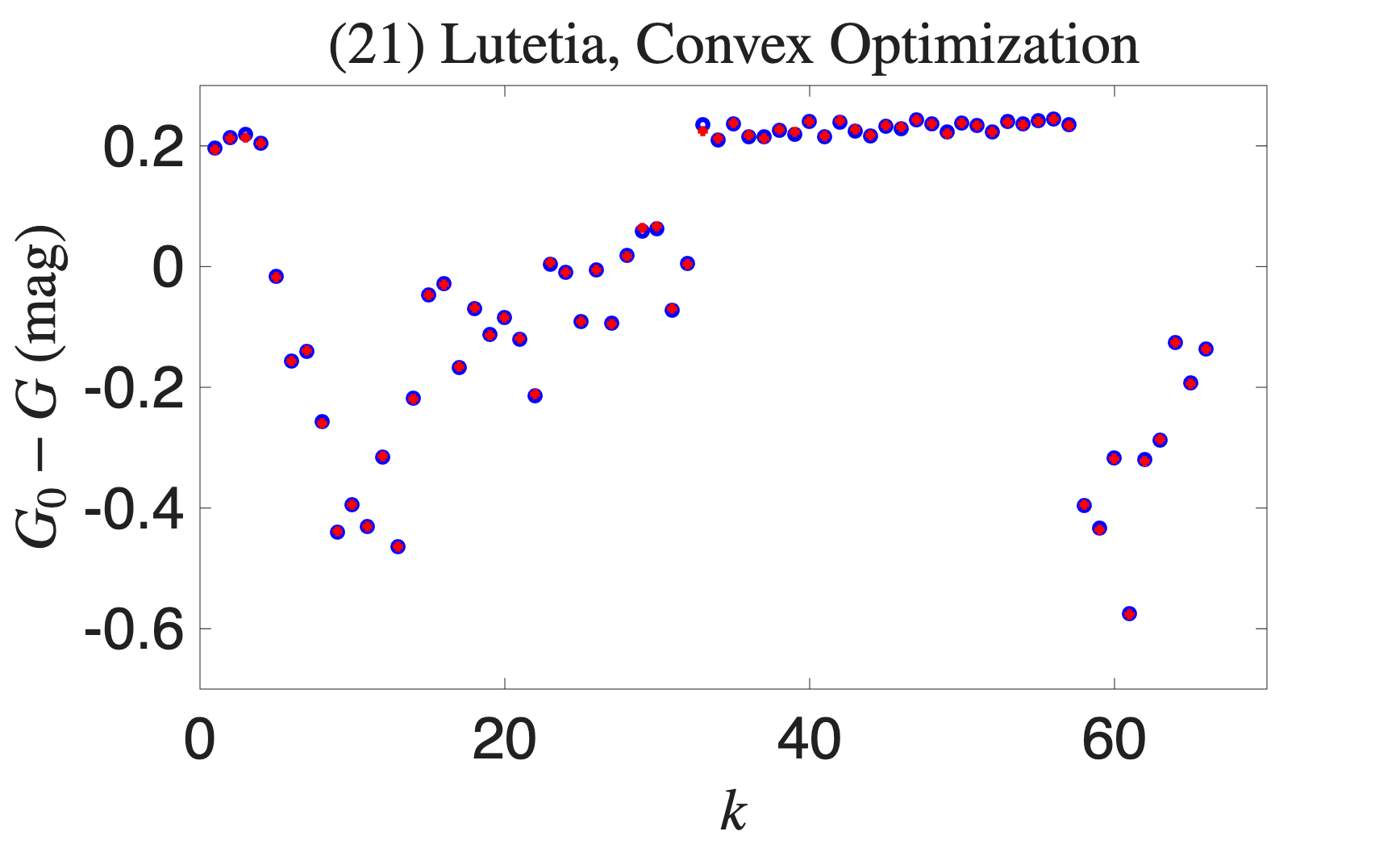}}}
\end{center}
  \caption[Modelled magnitudes of (21)~Lutetia] 
  {
   Modelled and observed magnitudes \gmag\ of the
    asteroid (21)~Lutetia (red crosses and blue circles, respectively, 58 points),
    relative to the mean of the magnitudes ($\gmag_0$).  Top: results obtained by using a
    high-resolution MPCD shape model }as a
    function of days (left) after the first observation ($t_0$), against the phase angle (middle), and as individual observations numbered in chronological order (right). Bottom: as on the top, but using convex inversion for a combined set of 66 \gdr{4}
    points and ground-based photometry from DAMIT \citep{Durechetal2010}. The graphs on the right, when compared to the others, illustrate the non-uniform distribution of the data points.
  \label{fig:cu4sso_LutetiaM}
\end{figure*}

\begin{figure*}[!ht] 
\begin{center}
{{\includegraphics[width=60mm]{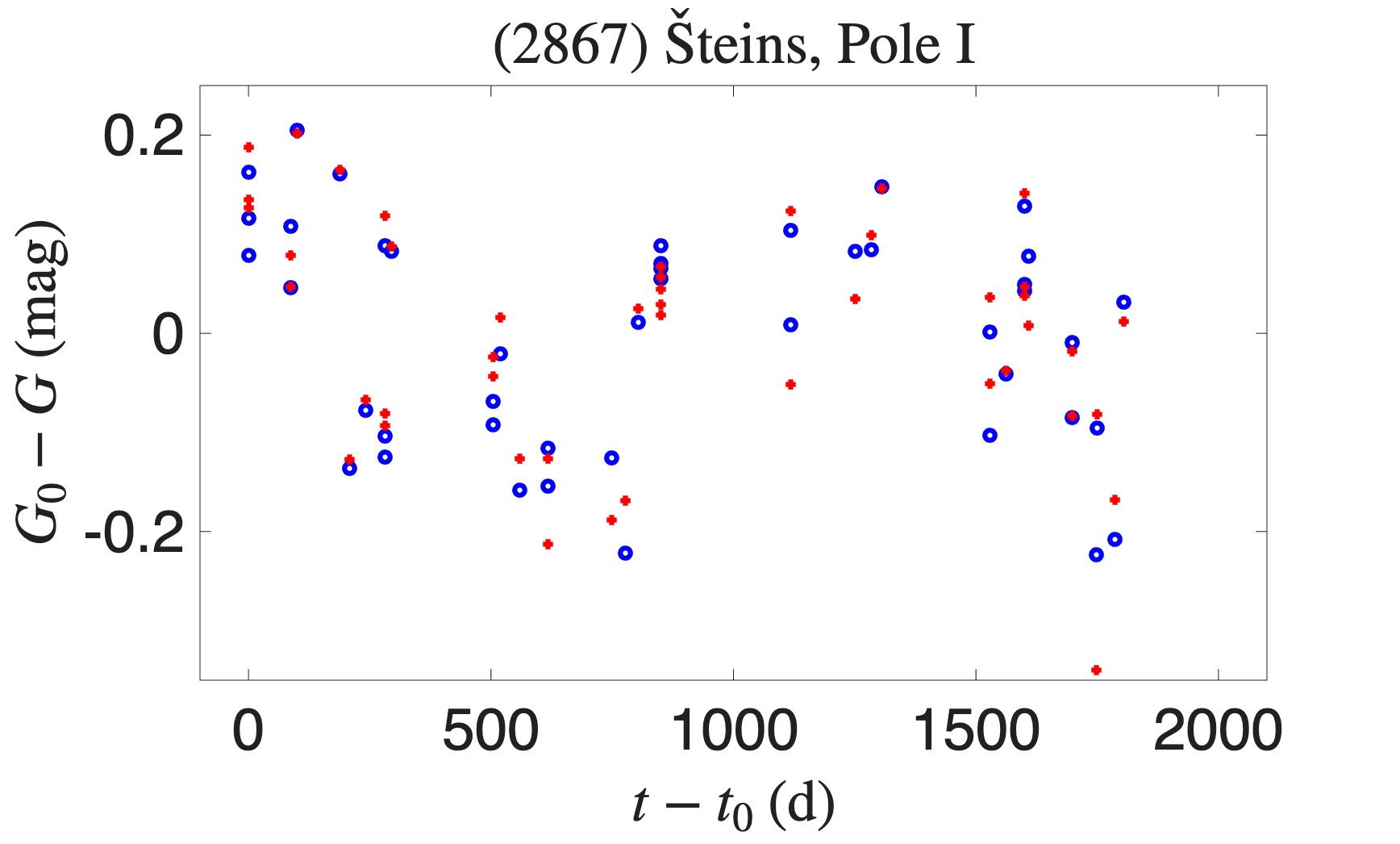}}
 {\includegraphics[width=60mm]{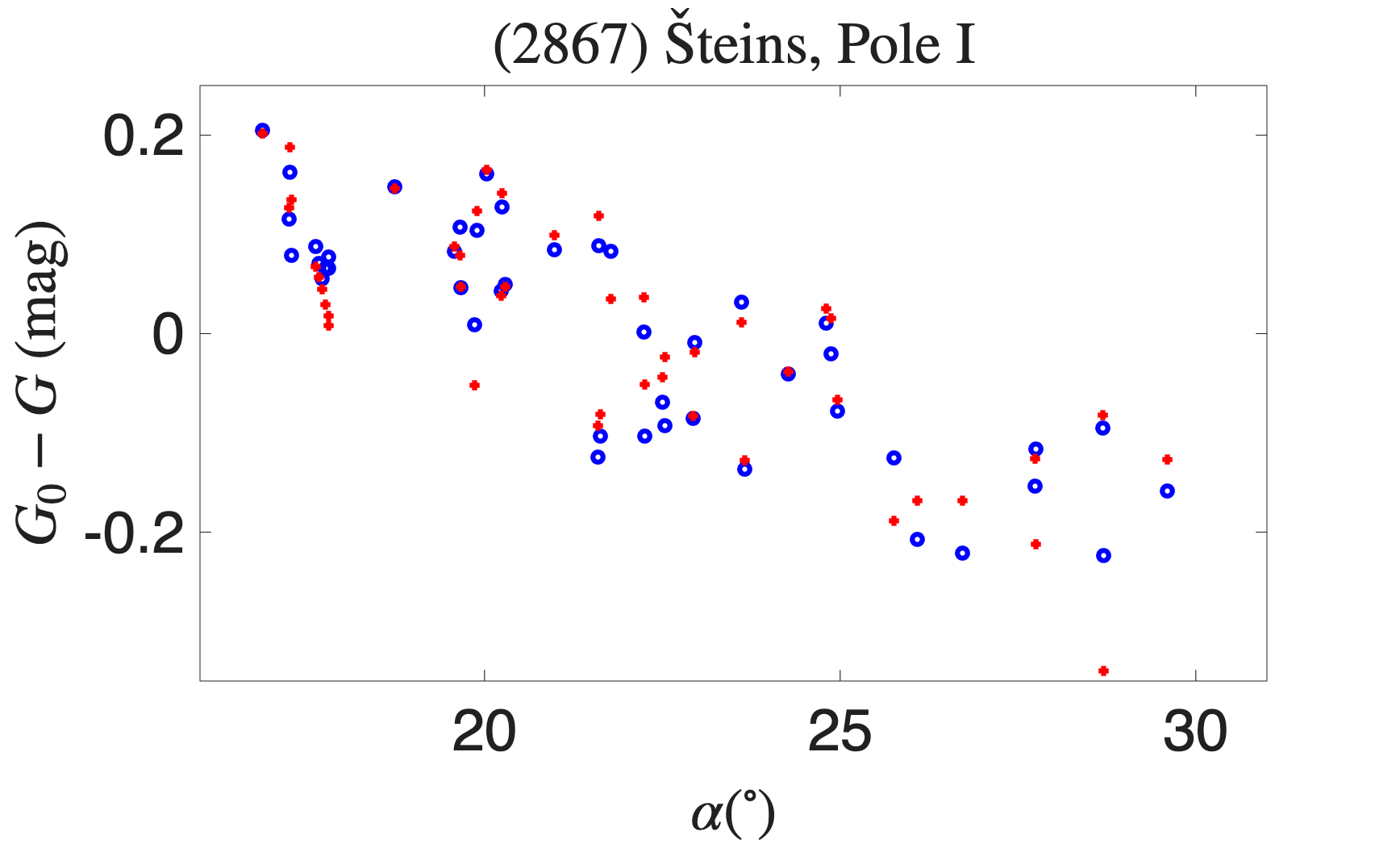}}
 {\includegraphics[width=60mm]{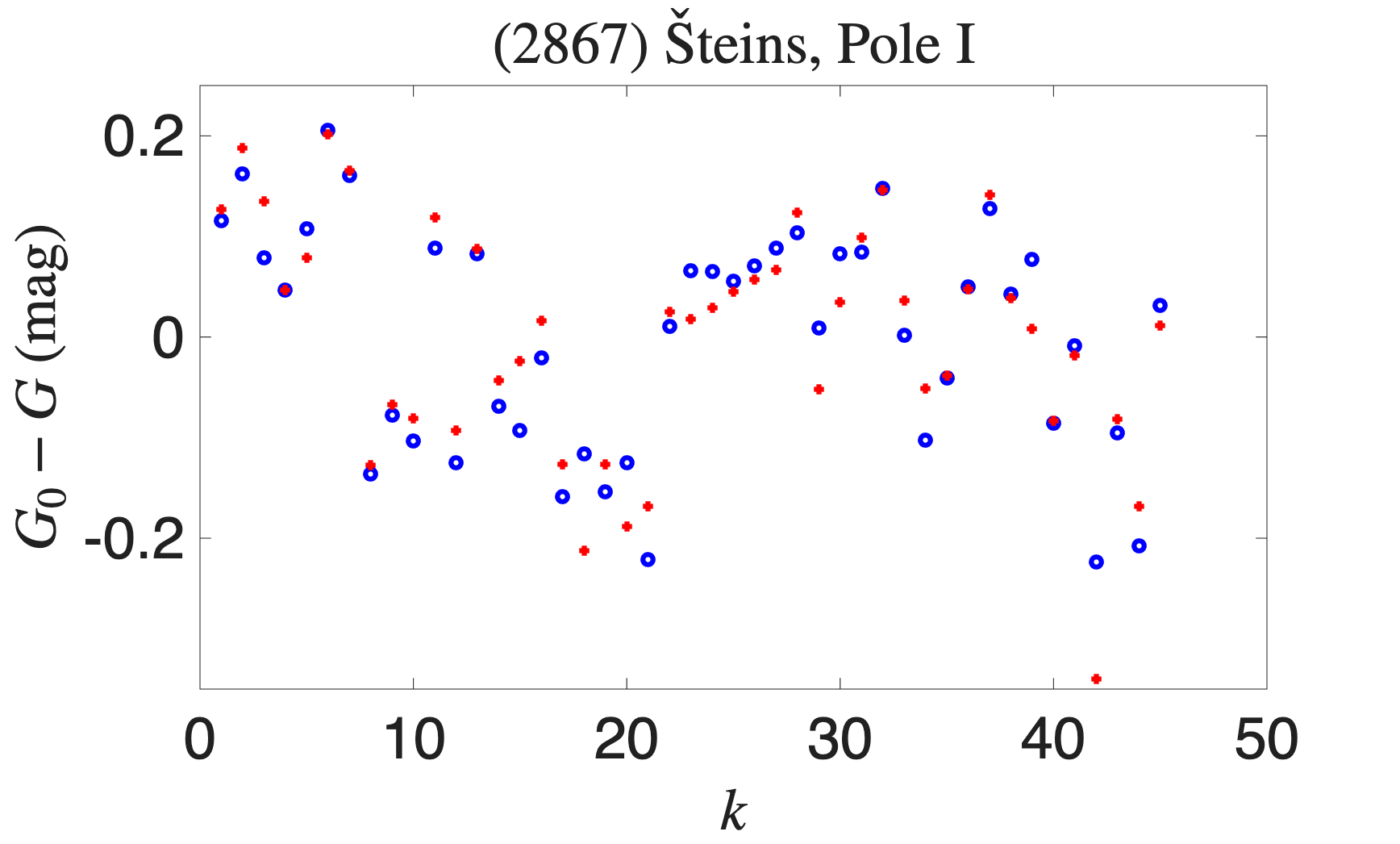}}}
\end{center}
\begin{center}
{{\includegraphics[width=60mm]{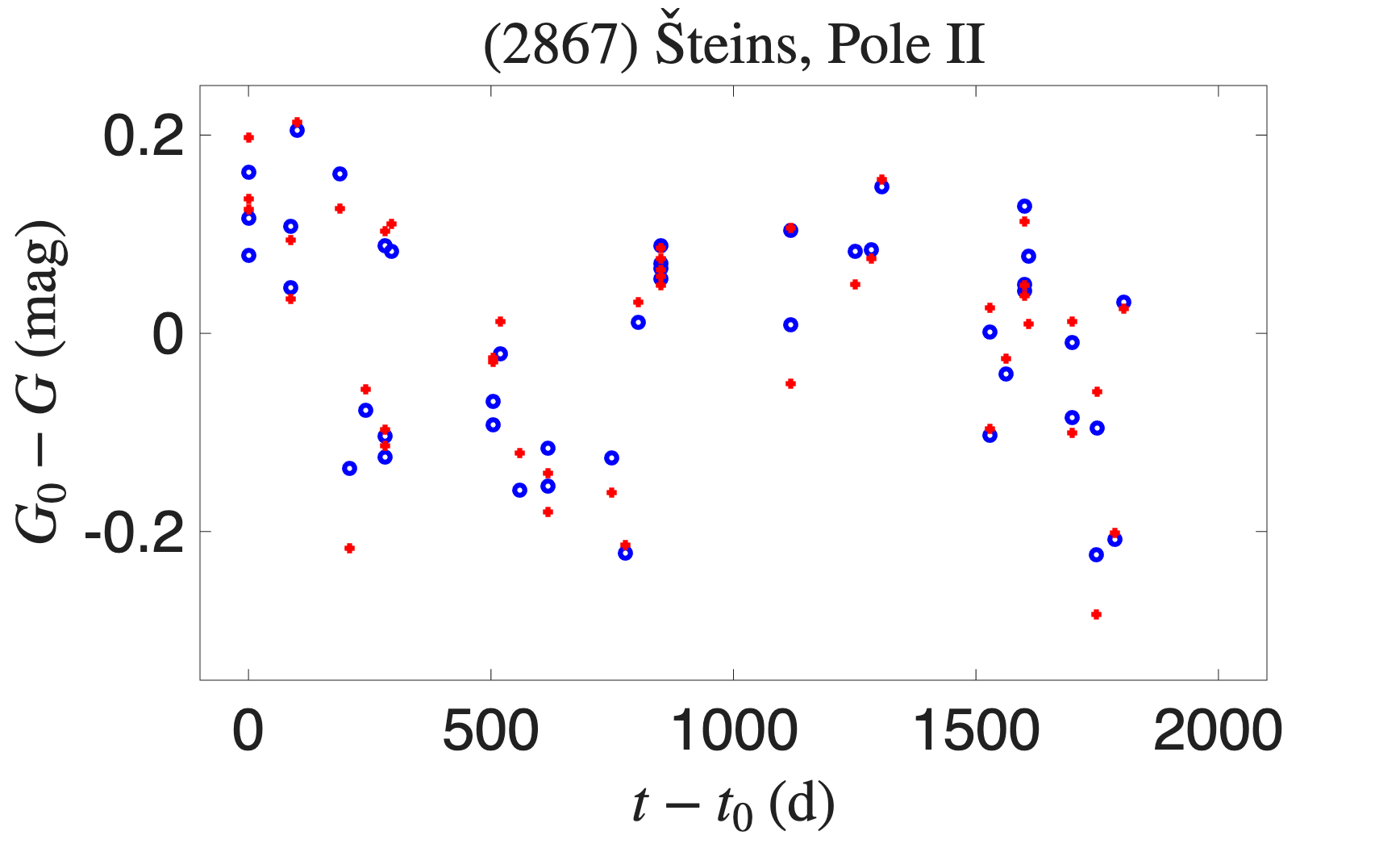}}
 {\includegraphics[width=60mm]{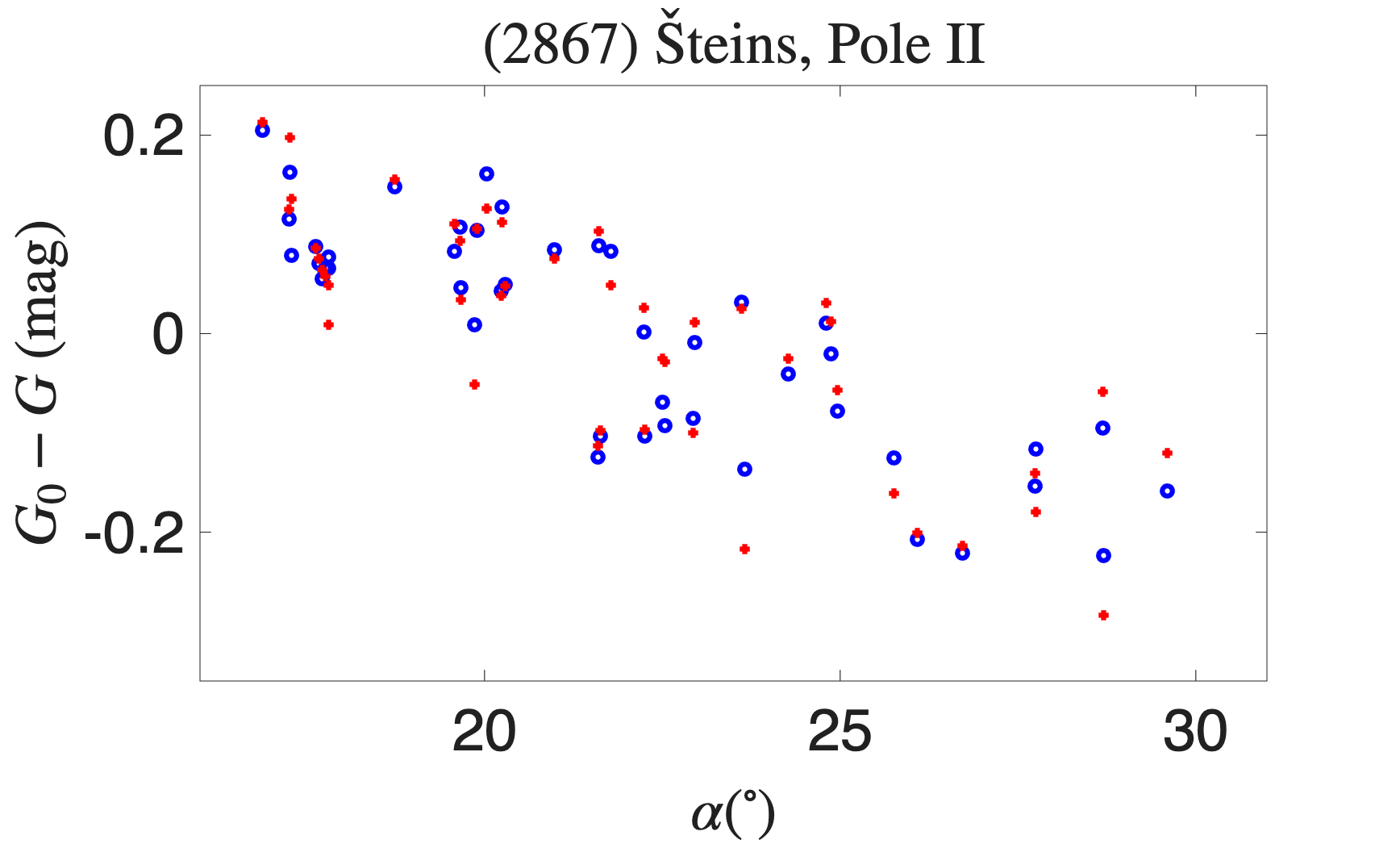}}
 {\includegraphics[width=60mm]{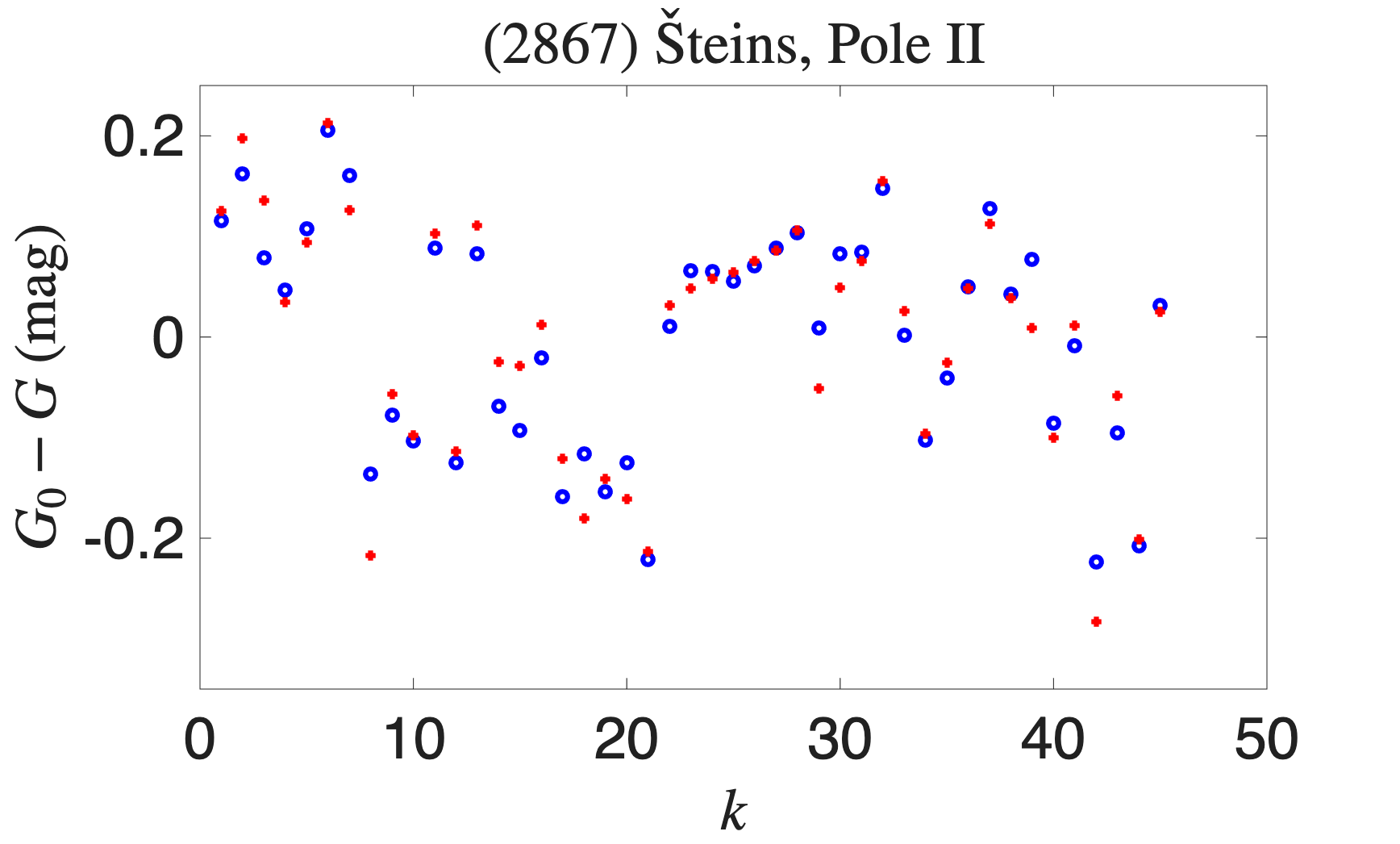}}}
\end{center}
  \caption[Modelled magnitudes of (2867)~\v{S}teins] {
  {Modelled and observed magnitudes \gmag\  of the
    asteroid (2867)~\v{S}teins (red crosses and blue circles,
    respectively, 45 points).}}  Top: results obtained for Pole~I relative to the mean of the magnitudes ($G_0$) using a high-resolution PDS shape model as a function of days (left) after the first observation ($t_0$), against the phase angle (middle), and as individual observations numbered in chronological order (right). Bottom: As on the top, but for Pole~II.
  \label{fig:cu4sso_SteinsM}
\end{figure*}

\section{Validation based on some SSOs visited by space probes}
\label{sec:insitudata}

In previous sections, the validation of \gdr{4} photometric inversion has been 
made by comparison with published results based on remote observations of many 
asteroids, for which we have not high-resolution images allowing us to derive very 
accurate shapes. 
In principle, however, the best possible validation of asteroid photometry 
should be based on comparison of photometric inversion results with spin and shape 
parameters of objects observed \textit{in situ} by space probes.
Unfortunately, such objects are extremely rare. The most detailed studies of
single asteroids have been obtained for (1) Ceres and (4) Vesta 
by the NASA Dawn rendezvous space probe 
\citep[see, for a review of the mission,][]{RussellRaymond2011}. 
Although this mission obtained results of unprecedented quality in the history of
asteroid exploration, the problem is that both of its targets are
far from being ideal targets for the purposes of validation of \gaia remote sensing 
photometry. Both objects are relatively very bright and are not point-like sources. 
This means that the interplay of their signal widths with their motion in the focal plane makes the measurement of their positions and, consequently, their apparent magnitudes  more difficult to be accurately determined than in the cases of "normal" asteroids.

With a diameter of nearly $1000$ km, Ceres is a nearly spherical dwarf planet, according to 
the official definition of the IAU.
This \textit{a priori} implies problems for the determination of a non-ambiguous rotation 
period and pole solution based on remote sensing photometric data. 
As for Vesta, its diameter is about one half of that for Ceres, 
but its shape is still that of an oblate spheroid. Moreover, as mentioned 
in Section \ref{LCDB}, its surface has been convincingly found to be heterogeneous in 
albedo. Therefore, it is not
surprising that the computed spin periods for Ceres and Vesta are found to be wrong,
and, in the case of Vesta, close to twice the true value.

Flyby and rendezvous space missions with other, smaller asteroids have been performed 
along the years. For the purposes of validation of \gaia photometry, we have used the obtained 
shape models, rotational parameters, and taxonomical classifications of (21)~Lutetia 
and (2867)~\v{S}teins, asteroids visited by the ESA Rosetta space mission. Our goal
is to study whether it is possible to validate the \gdr{4} SSO photometry
against what is known about the physical properties of these two asteroids. We note 
that (21)~Lutetia and (2867)~\v{S}teins have already been assessed in the 
documentations for \gdr{2}, DR3, and DR4.

For (21)~Lutetia and (2867)~\v{S}teins, \citet{Vernazzaetal2021} and the Planetary Data System provide up-to-date shape models as well as the rotation periods and pole orientations described in \tabref{tab:cu4sso_LutetiaSteins} \citep{FarnhamJorda2013, Jordaetal2012, Farnham2013, Sierksetal2011, Vernazzaetal2021}. The table also includes the Tholen taxonomical classifications of the two asteroids \citep{1984PhDT.........3T}.

The study on (21)~Lutetia with its 68 transit magnitudes obtained by \gaia was started (Case~I) by using a shape model derived from combined ground-based relative photometry and \gaia photometry with convex inversion methods 
\citep[e.g., ][]{Muinonenetal2020,Kaasalainenetal2001}. The results, shown in 
\figref{fig:cu4sso_LutetiaM}, showed that the \gaia measurements contributed to the shape modelling with outstanding, mmag-level residuals: an RMS value of 0.0022~mag was reached with $66$ magnitudes after omitting two points as outliers (see \figref{fig:cu4sso_LutetiaM}, graphs on the bottom). 
Next (Case~II), it was seen that using the best available shape model for this object \citep{Vernazzaetal2021}, constructed by combining together a high-resolution shape model based on disk-resolved imaging by the Rosetta probe \citep[complemented by ground-based relative photometry and silhouette observations;][]{Farnham2013} and VLT/SPHERE interferometric imaging, it was possible to produce a satisfactory fit to the \gaia observations. By optimizing the rotational phase of Lutetia and the slope of the phase curve implied by the Lommel-Seeliger scattering model, the
high-resolution shape model reproduced the \gaia photometry with an RMS value of 0.024~mag 
with 58 photometric points included and thus 8 points omitted as additional outliers (see \figref{fig:cu4sso_LutetiaM}, graphs on the top). The outliers concerned predominantly observations corresponding to the southern hemisphere of Lutetia that was not imaged by Rosetta and that is known to exhibit variegation of surface scattering properties \\citep{BARUCCI201223}. Overall, we interpreted the results as providing a strong indication that the \gaia data is in good agreement with the up-to-date high-resolution shape model, and that \gaia offers new information on the shape and surface characteristics at large.

For Lutetia, the photometric slopes implied by the Lommel-Seeliger scattering model 
were found to be in excellent mutual agreement in Cases I-II studied above. In the cases of 
convex optimization using \gdr{4} measurements (Case~I) and optimization of the rotational 
phase and slope using the
high-resolution shape model and all \gdr{4} measurements (II), the slopes were, respectively, 
$1.70$~mag~rad$^{-1}$ (or $0.0297$~mag~deg$^{-1}$) and $1.51$~mag~rad$^{-1}$ (or 
$0.0264$~mag~deg$^{-1}$). The small difference in these slopes can be explained by the different 
datasets incorporated into the modelling. Based on \citet{Penttilaetal2016}, \citet{Muinonenetal2020}, 
\citet{Martikainenetal2021},  and \citet{Muinonenetal2022}, the values are in good agreement with those 
corresponding to the typical slopes of the Tholen S-class and M-class asteroids. 

In the case of (2867)~\v{S}teins, there are two pole solutions (Poles I-II, see \tabref{tab:cu4sso_LutetiaSteins}), differing, essentially, only in terms of the zero point of the rotational phase. By directly using the shape model to reproduce the \gaia data, re-sampled at a $5$-degree resolution, the RMS values of the observed-minus-computed magnitudes turn out to be $0.039$~mag and $0.032$~mag for the two pole solutions. These
fits are based on 45 photometric points, that is, 4 points of the original set of 49 measurements had to be omitted as outliers. The fits were obtained by optimizing the pole orientation, rotational phase, and the photometric slope implied by the Lommel-Seeliger scattering model. In both cases, the optimized pole orientations remained within the uncertainties given in \tabref{tab:cu4sso_LutetiaSteins}. The photometric slope obtained values of $1.44$~mag~rad$^{-1}$ (or $0.0251$~mag~deg$^{-1}$; Pole {I) and $1.50$~mag~rad$^{-1}$ (or $0.0262$~mag~deg$^{-1}$; Pole} II). The values are slightly larger than what would be expected for a high-albedo E-class asteroid \citep{Penttilaetal2016,Muinonenetal2020,Martikainenetal2021,Muinonenetal2022},
but still in agreement with general expectations (see Sect. \ref{ssec:phaseang}). Considering the simplicity of the surface scattering modelling utilized, this is a good result depicted in \figref{fig:cu4sso_SteinsM}. 

For further insight, convex inversion for the shape, pole orientation, and photometric slope was carried out for (2867)~\v{S}teins with the set of 45 observations and a low maximum degree $l_{\rm max}=4$ in the spherical harmonics expansions. The RMS value reached an excellent value of $0.014$~mag in both Pole I and Pole II. The respective photometric slopes were mutually consistent at $1.36$~mag~rad$^{-1}$ (or $0.023.7$~mag~deg$^{-1}$) and  $1.41$~mag~rad$^{-1}$ (or $0.0246$~mag~deg$^{-1}$). The optimized pole orientations remained, again, within the uncertainties depicted in \tabref{tab:cu4sso_LutetiaSteins}. The resulting photometric slopes agree with values expected for $E$-class asteroids.

\begin{table*}[!ht]
  \caption[Rotational parameters and taxonomic classes of (9)~Metis, (15)~Eunomia, (16)~Psyche, (21)~Lutetia, and (48)~Doris]{Rotation period ($P$, in hours), ecliptic longitude and latitude of the pole ($\lambda$ and $\beta$, in degrees), and Tholen taxonomic classes \citep{1984PhDT.........3T} for the asteroids (9)~Metis, (15)~Eunomia, (16)~Psyche, (21)~Lutetia, and (48)~Doris$^a$.   
}
\begin{center}
    
\begin{tabular}{cccccccc} 
\hline\hline 
Asteroid    & $P$ & $\lambda$, $\beta$ & Class & $N_{\rm G}$ &$N_{\rm BP}$ & $N_{\rm RP}$& $N_\cap$  \\ 
\hline 
(9)~Metis    & 5.07917676 & 181.4, 22.7  & S & 67/66 & 66/-  & 66/-  & 66\\ 
(15)~Eunomia & 6.08275363 & 354.6, -69.8 & S & 47/47 & 47/46 & 47/41 & 41\\ 
(16)~Psyche  & 4.19594781 & 35.8, -9.6   & M & 49/49 & 47/44 & 47/44 & 44\\ 
(21)~Lutetia & 8.168271   & 52.0, -8.0.  & M & 66/65 & 65/-  & 65/-  & 60\\ 
(48)~Doris   & 11.89010537& 293.5, 51.7  & C & 72/70 & 71/70 & 69/67 & 65\\ 
\hline \\
\end{tabular}\\ 

\end{center} 

$^a$ The numbers of observations ($N_{\rm G}$, $N_{\rm BP}$, and $N_{\rm RP}$ are also shown for the G, BP, and RP bands, respectively, as well as the total number of \gdr{4} observations and the number remaining after outlier rejection in phase curve fitting using a linear model in the magnitude range. $N_\cap$ is the number of observations for the common epochs.\\

\end{table*}
\label{tab:rgb} 

\begin{table}[!ht]
  \caption[Photometric slopes and rms-values]
    {Photometric slopes ($\beta_{G,BP,RP}$, in mag~rad$^{-1}$) and rms values (rms$_{G,BP,RP}$, in mmag) for the asteroids (9)~Metis, (15)~Eunomia, (16)~Psyche, (21)~Lutetia, and (48)~Doris.$^a$}
\begin{center}
    
\begin{tabular}{ccccccc} 
\hline\hline 
Asteroid & $\beta_{\rm G}$ & rms$_{\rm G}$ & $\beta_{\rm BP}$ & rms$_{\rm BP}$ & $\beta_{\rm BR}$ & rms$_{\rm RP}$  \\ 
\hline 
(9)~Metis    &  1.88 & 28 & & & & \\ 
(15)~Eunomia &  1.72 & 20 & 1.77 & 63 & 1.60 & 77 \\ 
(16)~Psyche  &  1.85 & 45 & 2.06 & 56 & 2.17 & 63 \\ 
(21)~Lutetia &  1.50 & 41 & & & & \\ 
(48)~Doris   &  1.70 & 36 & 1.84 & 73 & 1.78 & 84\\ 
\hline
\end{tabular}
\end{center}

$^a$ Due to large numbers of outliers, the photometric slopes $\beta_{BP,RP}$ have not been included for Metis and Lutetia.

\label{tab:betrms} 
\end{table}

In conclusion, our validation shows that \gaia epoch photometry, appropriately filtered to eliminate outliers, has in the considered cases an accuracy better than $0.01$-$0.02$~mag. First, the limitations on the shape model accuracy do not allow us to push the analysis further. Second, we are assuming the same Lommel-Seeliger scattering model to be valid everywhere on the surface of Lutetia. In particular, we are assuming that a single combination of geometric albedo and scattering phase function is representative of the entire surface. 
Third, we cannot rule out the possibility that the sample published in \gdr{4} may include  some slightly less accurate data.

\begin{figure*}[!ht] 
\begin{center}
{{\includegraphics[width=60mm]{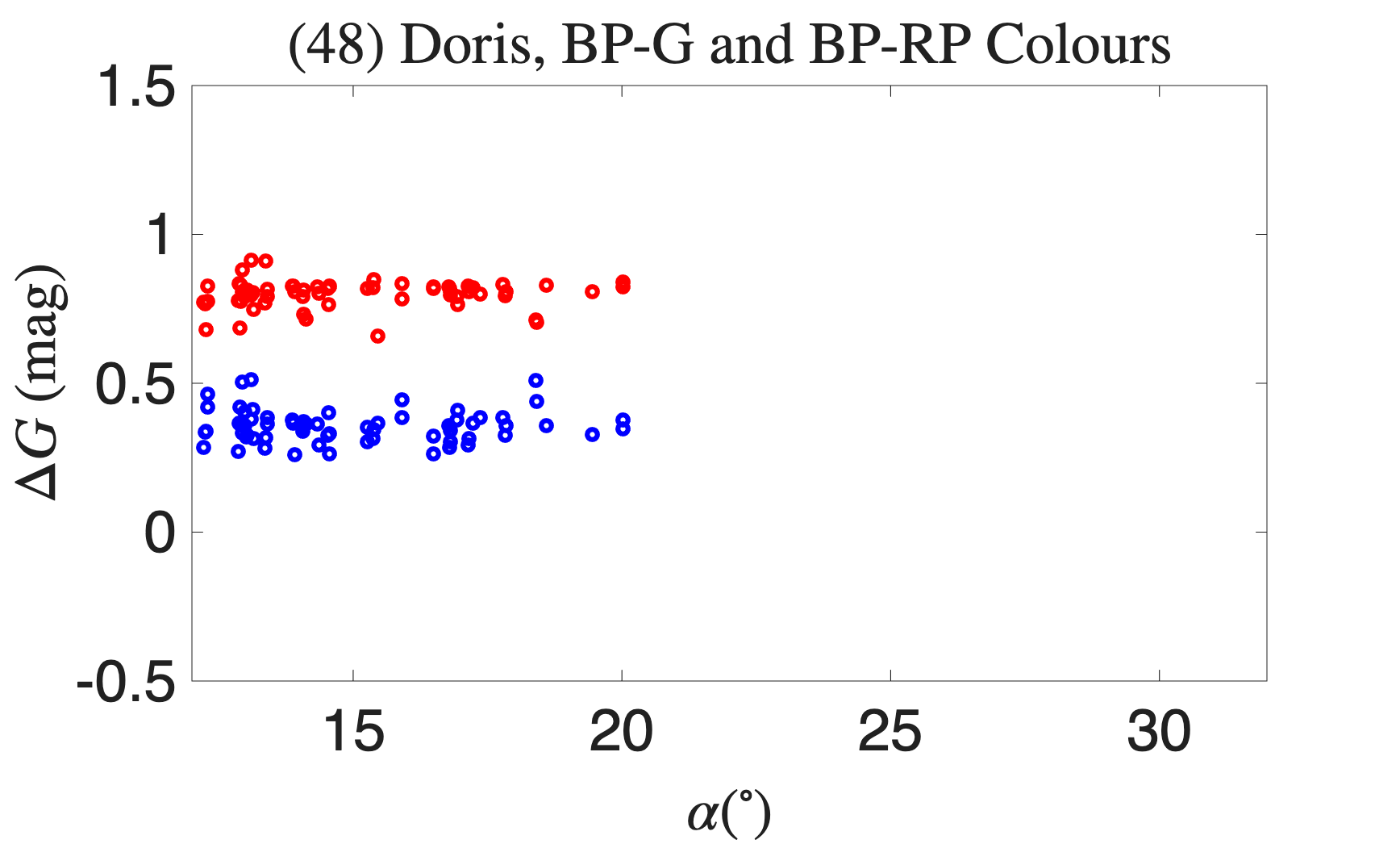}}
 {\includegraphics[width=60mm]{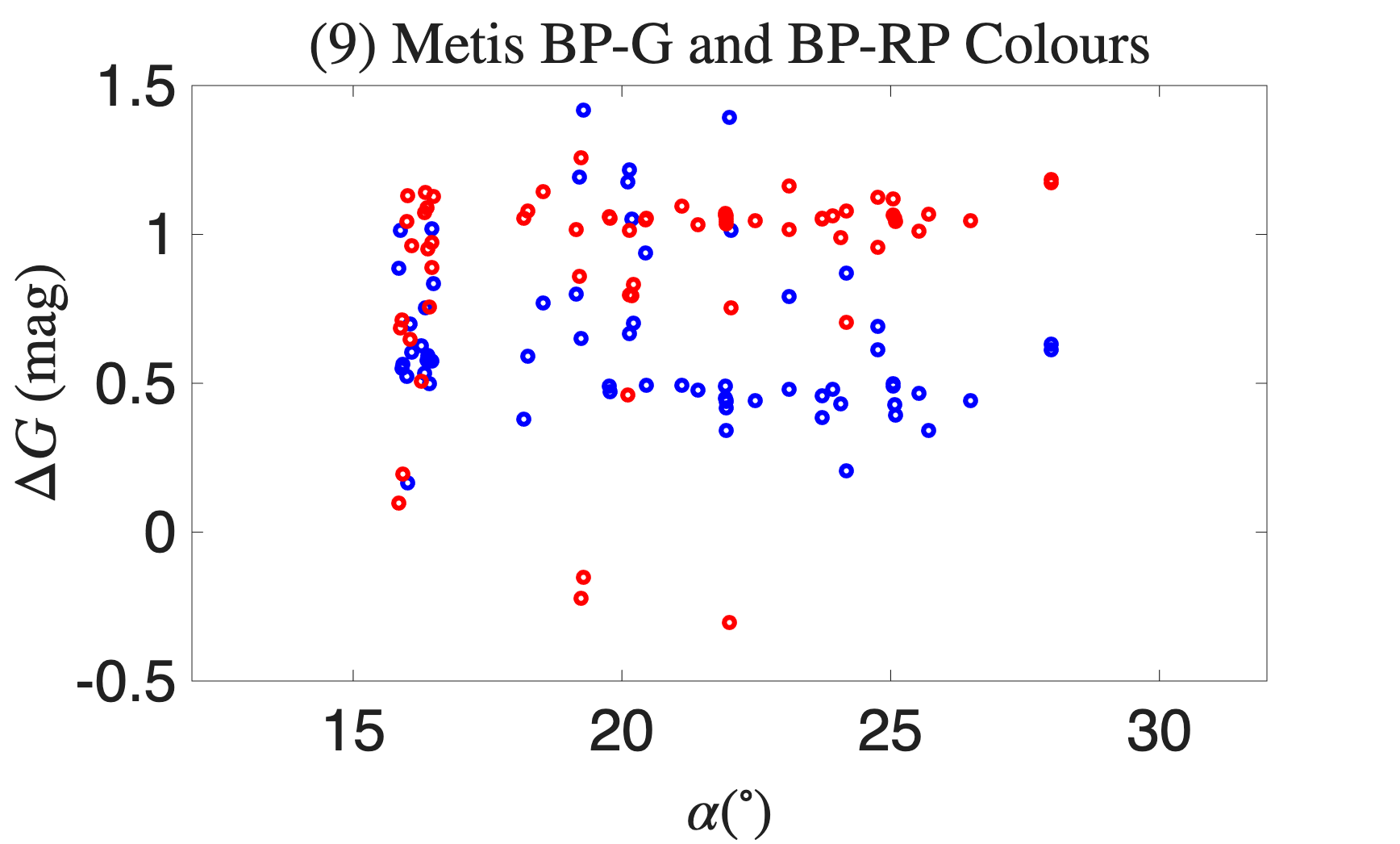}}
 {\includegraphics[width=60mm]{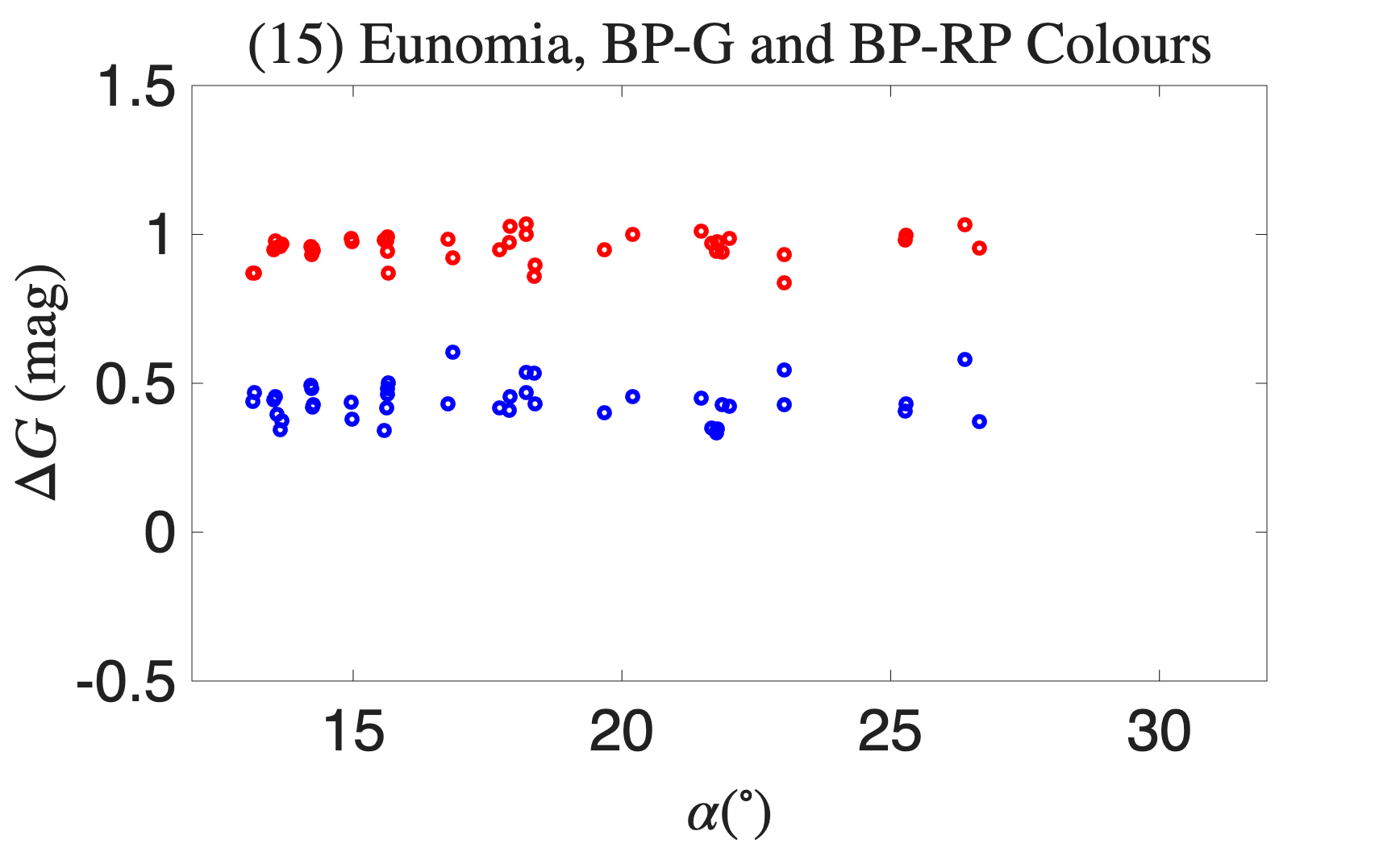}}}
\end{center}
\begin{center}
{{\includegraphics[width=60mm]{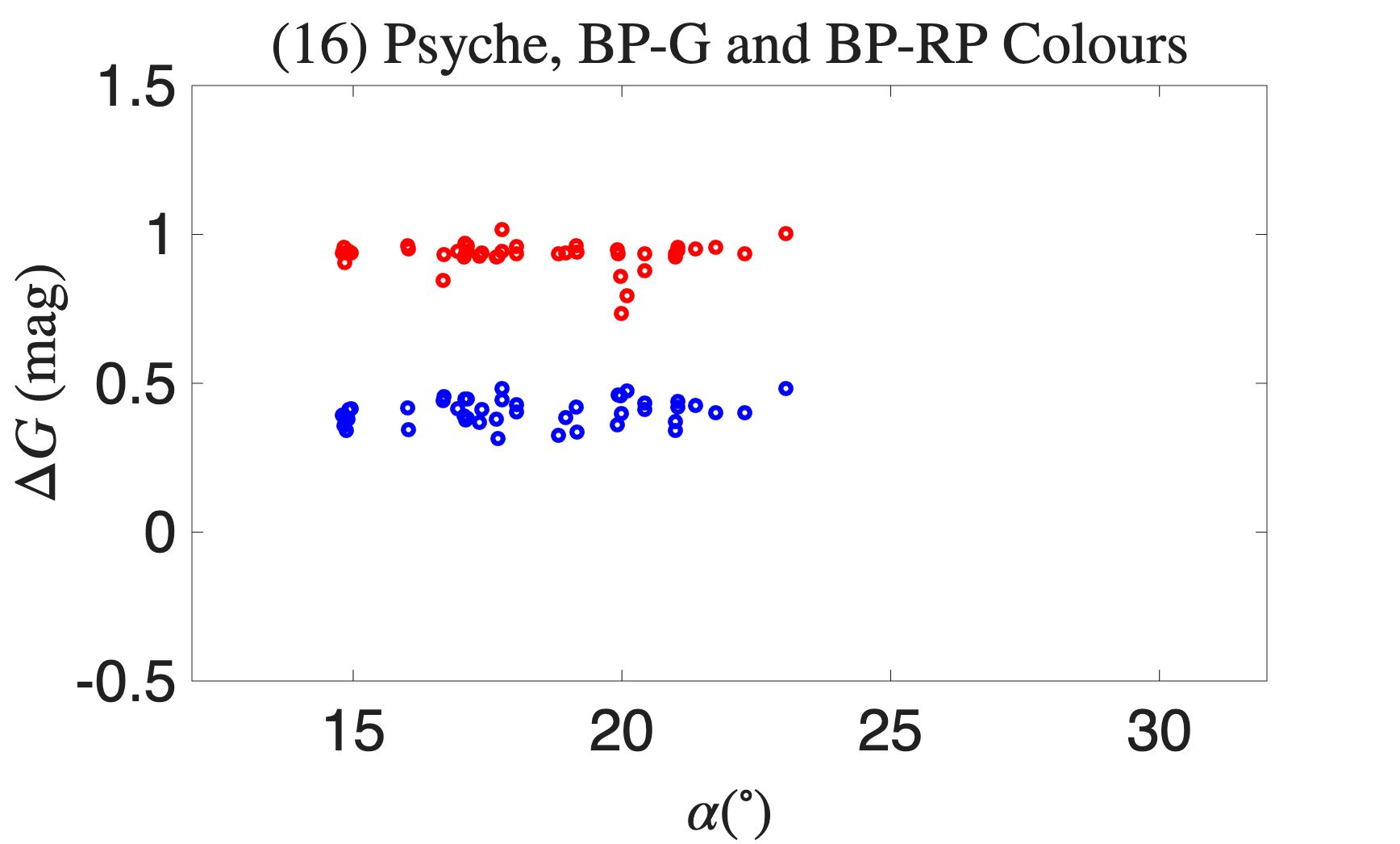}}
 {\includegraphics[width=60mm]{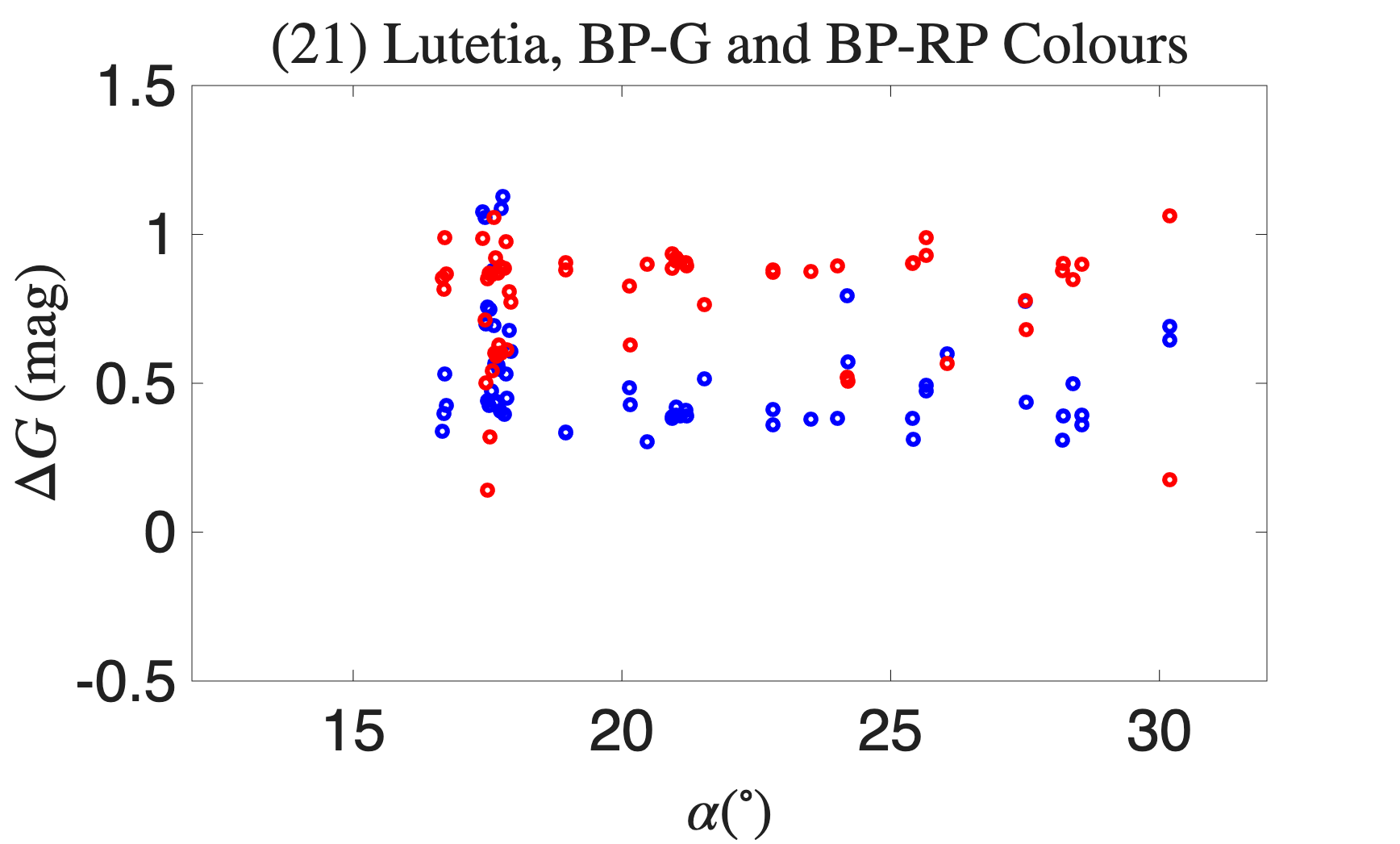}}}
\end{center}
  \caption[B-G and B-R colours]{Magnitude differences (colours) BP-G (blue) and BP-RP (red) as a function of phase angle for the C-class asteroid (48)~Doris (top, to the left), the S-class asteroids (09)~Metis and (15)~Eunomia (top, middle and to the right), and the M-class asteroids (16)~Psyche and (21)~Lutetia (bottom, to the left and right, respectively).} Even though the Metis colours are very noisy, trends can be distinguished that are consistent with the Eunomia colours. Lutetia's colours are also noisy, but the main trends are in agreement with the Psyche colours. Based on the BP-RP colours, the Doris colours can be separated from those of all others.
  \label{fig:colours}
\end{figure*}

\section{Blue and Red data}
\label{sect:BPRP}

The BP and RP photometry of the asteroids (9)~Metis, (15)~Eunomia, (16)~Psyche, (21)~Lutetia, and (48)~Doris was studied in detail analogously to the G-band studies in the previous section for the asteroids (21)~Lutetia and (2867)~\v{S}teins (see Table 3 for summary information of the asteroids and the \gdr{4} data points). First, in addition to Lutetia already discussed above, \citet{Vernazzaetal2021} offer high-resolution shape models together with rotational states for Metis, Eunomia, Psyche, and Doris, too. Second, the Lommel-Seeliger surface scattering model was utilized by incorporating a phase function corresponding to a linear equivalent-sphere disk-integrated phase curve dependency in the magnitude scale across the phase-angle range of the observations. Third, the rotational phase was determined using the G-band photometry and then kept fixed for the BP and RP analyses, in agreement with our general working hypothesis of using only the G-band data in the photometric inversion.

Table~\ref{tab:betrms} documents the photometric slopes ($\beta_{G,BP,RP}$) of the assumed linear phase function together with the rms values of the fits. For Metis and Lutetia, only G-band magnitudes were modeled, due to the substantial variegation of BP and RP magnitudes for large numbers of observations. We note that, in the case of Lutetia, \citet{Belskayaetal2010} on the basis of multi-band photometry and polarimetry in $V$, concluded that "the closest meteorite analogues of Lutetia's surface composition are particular types of carbonaceous chondrites, or Lutetia has specific surface composition that is not representative among studied meteorites."
This means that the M-classification of this asteroid had been found to be questionable.

For Eunomia, Psyche, and Doris, the BP and RP magnitudes were largely consistent with each other, allowing for meaningful modelling. However, as can be seen in Table~\ref{tab:betrms}, the rms values were larger, by tens of percent to a factor of several, than those in the G-magnitude modelling. Whereas the BP and RP phase curves show significant potential for asteroid classification, the uncertainties substantially larger than those in the G-band magnitudes support the working hypothesis presently adopted: only the G magnitudes have been used in the photometric inversion of rotational states and triaxial ellipsoid shapes. 

Figure~\ref{fig:colours} shows the colours, that is, the magnitude differences, for the BP and G (BP-G colour index) and the BP and RP 
(BP-RP colour index) for coinciding epochs (see Table~\ref{tab:rgb} for the numbers of observations). It is worth noting that these colours follow purely from the DR4 observations and are independent of theoretical models. It is seen that the colours of the S-class asteroids Metis and Eunomia (Fig.~\ref{fig:colours}, top) are mutually consistent and so are the colours of the M-class Psyche and Lutetia (Fig.~\ref{fig:colours}, middle). The colours of the C-class Doris stand out from S- and M-class values, in particular, as far
as the BP-RP colours are concerned. 

Beside the reflectance spectra, the colours provide valuable integrated constraints to be considered in future development of asteroid taxonomic classification. The linear phase angle dependencies are subtle and their detailed analyses are also left for a future study. 

\section{Conclusions and perspectives}\label{sect:conclusion}

\gaia photometric measurements of SSOs, including primarily asteroids, 
are an important source of information about these bodies. This paper shows 
that \gdr{4} photometric data for these objects are generally of a high 
quality. Expectations concerning the phase-magnitude behaviour are confirmed. 
A most direct confirmation comes from the \gdr{4} data 
obtained for (21) Lutetia and (2867)~\v{S}teins, whose shape and surface
properties have been obtained by \textit{in situ} exploration. In addition, in 
cases for which even relatively small numbers of sparse 
photometric data are available, the results of \gdr{4} photometric inversion 
have been found to be in good agreement with the best results of decades of 
ground-based photometric observations, as far as the determination of the spin 
period is concerned.
Also the determination of the asteroid poles look quite satisfactory in general 
terms, in spite of using simple assumptions about object shapes and surface
scattering properties.

Compared to the results of analyses of photometric data obtained in previous \gaia data releases, it seems fairly evident that, not unexpectedly, the
overall good performances of the photometric inversion algorithm have been 
noticeably improved by the choice of doing $30$ genetic attempts for each 
asteroid having a sufficient number of transits with satisfactory magnitude 
uncertainty. 

Of course, the good performances of the photometric inversion for asteroids included in the 
LCDB and DAMIT repositories means that we have good reasons to expect that the \gdr{4} 
solutions are of good quality also for the high number of asteroids (many thousands)
for which \gdr{4} constitutes the only one, or the most important data source. In other words, 
\gdr{4} offers a large database of reliable rotational and overall physical properties 
which only awaits to be systematically exploited. 

A first, obvious application will be that of the distribution of spin rate for a 
large sample of the asteroid population, including the relative fraction of slow
rotators, whose abundance has been found to be probably underestimated in recent
studies \citep{Cellinoetal2024}. The same authors also noted that slow rotation can also be 
related to the existence of complex rotators. 

Speaking about likely future developments, we cannot forget the perspectives that are open for what concerns the determination of asteroid albedos.
This physical parameter quantifies 
the overall reflectivity of an SSO surface, which depends on its composition and surface
texture, and can vary over a factor of about $10$ among the asteroid population.
As already mentioned in Section \ref{ssec:phaseang}, \gaia data does not cover the 
interval of phase angle between solar opposition and about $12^\circ$. This is in 
principle a strong limitation for any attempt to determine the albedo, which requires 
in principle data obtained at zero phase angle.
In this respect, however, the slope of the phase-magnitude relation of asteroids has been found 
to be related to both the geometric albedo and to the taxonomic classification 
based on spectral reflectance properties 
\citep[see, for instance,][]{Shevetal2016, Penttilaetal2016}. 
The challenging problem of albedo determination, therefore, becomes that of the 
calibration of the slope-albedo relation for objects belonging to different 
taxonomic classes.
Therefore, it is 
reasonable to predict that the results obtained in the analysis of \gaia photometric
data published on \gdr{4}, together with BP ad RP photometric data, mainly for what concerns colour indices (see Sect. \ref{sect:BPRP}),
\gaia reflectance spectra and taxonomic classification described in \citet{DR4-DPACP-271}, 
might be powerful tools to determine the geometric albedo for thousands of asteroids.

As discussed in Section \ref{ssec:famiglie}, another important subject is the one
of studies of dynamical families, in which photometry can add information
about the sense of rotation, to complement evidence based on dynamical behaviour
leading also to estimates of the ages of these collisional groups, as preliminarily shown in the \citet{DR4-DPACP-263} paper, recently submitted for publication.

We are approaching the epoch in which the whole results obtained by \gaia during
its operational life, including mission extensions, will be fully made public
in \gdr{5}.
For the moment, based on the results that have been already obtained so far, 
we can be very optimistic. The long awaited "Gaia revolution" in asteroid science,
is in motion, and the preliminary evidence shown by the 
different papers devoted to small SSOs in \gdr{4} in the fields of dynamical,
spectroscopic, and photometric properties are strong indicators of rapid and crucial 
developments.

\section{Data availability} See Appendices A and B.

\begin{acknowledgements}
This work presents results from the European Space Agency (ESA) space mission {\it Gaia}. {\it Gaia} data are being processed by the {\it Gaia} Data Processing and Analysis Consortium (DPAC). Funding for the DPAC is provided by national institutions, in particular the institutions participating in the {\it Gaia} Multilateral Agreement (MLA). The {\it Gaia} mission website is \url{https://www.cosmos.esa.int/gaia}. The {\it Gaia} archive website is \url{https://archives.esac.esa.int/gaia}. The detailed list of acknowledgements for the {\it Gaia} mission and data processing can be found in \citet{DR4-DPACP-297} and at \url{https://gea.esac.esa.int/archive/documentation/GDR4/Miscellaneous/sec_acknowl}. Instructions for how to acknowledge the use of {\it Gaia} data are given at \url{https://www.cosmos.esa.int/web/gaia-users/credits}.\\ 
AC acknowledges support by the Agenzia Spaziale Italiana (ASI) through contract 2025-10-HH.0 to the Italian Istituto Nazionale di Astrofisica (INAF), and the Italian Ministry of Education, University, and Research. KM's research has been supported by the Research Council of Finland grants 336546 and 359893. Federica Spoto kindly provided an updated list of family members that was used in section \ref{ssec:famiglie}.
\end{acknowledgements}

\bibliographystyle{aa} 
\bibliography{dpac,dr4_ref} 
 
\begin{appendix}
\section{Archive Table}
Photometric inversions result are present in the table \texttt{gaiadr4.sso\_source}. 
\begin{itemize}
\item \texttt{spin\_period}: Spin period in hours. It can be negative, and in that case this means that the sense of rotation is retrograde.
\item \texttt{spin\_period\_error}: The error in the spin period resulting from inversion of disk-integrated photometric data.
\item \texttt{pole\_long}: Ecliptic longitude of the rotation pole.
\item \texttt{pole\_long\_error}: Error in the computed ecliptic longitude of the rotation pole.
\item \texttt{pole\_long2}: Pole Longitude second solution
\item \texttt{pole\_lat}: Ecliptic latitude of the rotation pole.
\item \texttt{pole\_lat\_error}: Error in the computed ecliptic latitude of the rotation pole.
\item \texttt{pole\_lat2}: Pole Latitude second solution
\item \texttt{ba\_ratio}: The b/a axial ratio of the triaxial ellipsoid shape of the object.
\item \texttt{ba\_ratio\_error}: The error in the resulting b/a axial ratio coming from the inversion of disk-integrated photometric data.
\item \texttt{ba\_ratio2}: b/a axial ratio second solution.
\item \texttt{ca\_ratio}: The c/a axial ratio of the triaxial ellipsoid shape of the object.
\item \texttt{ca\_ratio\_error}: The error in the resulting c/a axial ratio coming from the inversion of disk-integrated photometric data.
\item \texttt{ca\_ratio2}: c/a axial ratio second solution.
\item \texttt{phot\_inv\_sol\_residuals}: Average residuals of photometry inversion solution.
\item \texttt{mag\_phase\_slope}: Slope of supposedly linear phase - magnitude relation.
\item \texttt{mag\_phase\_slope\_error}: Error in slope of mag-phase.
\item \texttt{mag\_phase\_slope2}: Slope of mag-phase second solution.
\item \texttt{extrapolated\_mag}: Magnitude extrapolated at phase angle equal to zero
\item \texttt{extrapolated\_mag\_error}: Error on the magnitude extrapolated at phase angle equal to zero.
\item \texttt{ref\_epoch\_phot}: Epoch of the first accepted transit of the object selected for the computation of the photometric
inversion
\item \texttt{phi0}: Reference rotational phase
\item \texttt{phi02}: Reference rotational phase second solution
\item \texttt{n\_photometry\_transits}: Number of transits used for the photometric inversion.
\item \texttt{phot\_inversion\_flags}: Flags describing the reasons why a solution was not considered valid (bit 0 to 2) and other properties that can be relevant to quickly assess the quality of the solution (bit 3 to 6). If one of the bits 0, 1 or 2 is equal to 1, the solution
is rejected and its related fields are null
Detailed description:
\begin{itemize}
\item Bit 0: there are less than 25 accepted transits
\item Bit 1: more than a single valid solution for the rotation period
\item Bit 2: linear magnitude-phase slope outside the ]0.02, 0.06[ mag/deg range
\item Bit 3: inversion solution residuals outside the optimal range
\item Bit 4: computed rotation period outside the optimal range
\item Bit 5: the shape is close to an oblate spheroid (high b/a ratio)
\item Bit 6: the shape is strongly elongated / flattened (low b/a ratio)
\end{itemize}
Precise values for the thresholds used to set bits 3 to 6 are given in the documentation. Reliable solutions will have all bits set to 0.

\end{itemize}

\section{ADQL queries}\label{adql}
The following query allowes us to extract reliable results for the spin period and the poles (with the second solution if found) for all asteroids.
{\small
\begin{verbatim}
SELECT sso.number_mp, 
        sso.denomination,
        sso.type, 
        sso.spin_period, 
        sso.pole_long, 
        sso.pole_long2, 
        sso.pole_lat, 
        sso.pole_lat2
FROM gaiadr4.sso_source as sso
WHERE sso.spin_period IS NOT NULL
    AND type = 3
ORDER BY sso.number_mp ASC
\end{verbatim}
}

This query is an example to retrieve all information produced by the photometric inversion pipeline for all type of sources having a fitted shape strongly elongated (bit 6 at 1 for phot\_inversion\_flags).
{\small
\begin{verbatim}
SELECT sso.number_mp, 
        sso.denomination, 
        sso.type, 
        sso.spin_period, 
        sso.pole_long, 
        sso.pole_long2, 
        sso.pole_lat, 
        sso.pole_lat2, 
        sso.ba_ratio, 
        sso.ba_ratio2, 
        sso.ca_ratio, 
        sso.ca_ratio2, 
        sso.mag_phase_slope, 
        sso.mag_phase_slope2,
        sso.phot_inv_sol_residuals,
        sso.phi0, 
        sso.phi02, 
        sso.extrapolated_mag,
        sso.phot_inversion_flags
FROM gaiadr4.sso_source as sso
WHERE MOD(FLOOR(phot_inversion_flags / 64), 2) = 1
ORDER BY sso.number_mp ASC
\end{verbatim}
}

\end{appendix}

\end{document}